\documentclass[reprint,aps,pra,superscriptaddress,amsmath,amssymb,floatfix]{revtex4-2}
\usepackage[T1]{fontenc}
\usepackage{lmodern}
\usepackage{mathtools}
\usepackage{graphicx}
\usepackage{booktabs}
\usepackage{enumitem}
\usepackage[hidelinks]{hyperref}
\usepackage{xcolor}
\newcommand{\ket}[1]{|#1\rangle}
\newcommand{\bra}[1]{\langle #1|}
\newcommand{\e}{\mathrm{e}}
\newcommand{\ii}{\mathrm{i}}

\newcommand{\ff}[2]{#1^{\underline{#2}}}
\newcommand{\dd}{\delta}
\newcommand{\Jc}{\mathsf{J}}   
\newcommand{\id}{\mathbb{I}}
\newcommand{\Rf}{\mathcal{R}}  

\begin{document}

\title{Quantum state transfer in zig-zag and dome spin chains:\\ Exact solutions and effective dynamics}

\author{Lucía Morey}
\affiliation{Centre de recherches mathématiques, Université de Montréal, Montréal (Québec) H3C 3J7, Canada}
\author{Rafael I. Nepomechie}
\affiliation{Physics Department, University of Miami, Coral Gables, Florida 33124, USA}
\author{Christino Tamon}
\affiliation{Department of Computer Science, Clarkson University, Potsdam, New York 13699, USA}
\author{Luc Vinet}
\affiliation{Centre de recherches mathématiques, Université de Montréal, Montréal (Québec) H3C 3J7, Canada}
\author{Alexei Zhedanov}
\affiliation{Euler International Mathematical Institute, St.~Petersburg, Russia}

\begin{abstract}
Two spin chains have recently been designed to protect quantum state transfer on superconducting processors by detuning selected qubits, which then remain weakly populated. Their identification with two known exactly solvable models, the dual $-1$ Hahn chain for the zig-zag architecture and the dual Hahn chain for the dome architecture, shows that they suppress the population of the detuned qubits by two distinct mechanisms. In the large-detuning limit, the zig-zag chain reduces to a Krawtchouk chain on the undetuned sites, whereas the dome chain reduces to a two-level system formed by its ends. We establish both reductions with uniform-in-time error bounds and quantify the trade-offs between population suppression, coupling strengths and transfer times: at fixed maximal coupling and chain length (five sites or more), the bounds on the population of the detuned sites decrease as the inverse square of the physical transfer time for the zig-zag chain and as its inverse for the dome chain. In both models, high-fidelity transfer becomes asymptotically insensitive to the arithmetic conditions required for perfect transfer. We prove that mirror-symmetric chains with alternating fields and an odd number of sites greater than three cannot exhibit nontrivial fractional revival between their ends, explaining the symmetry-breaking deformation implemented experimentally. Finally, we unify the zig-zag and para-Krawtchouk chains within a single spectral family and characterize the restrictions on state transfer and fractional revival in its different regimes.
\end{abstract}

\maketitle

\section{Introduction}\label{sec:intro}

Two engineered spin chains have recently been proposed for quantum state transfer and the generation of entanglement between distant qubits on superconducting processors through free evolution. The zig-zag chain of Wang \emph{et al.}~\cite{Hefei}, realized on the Wukong processor, features alternating qubit frequencies that keep every other qubit weakly populated during the transfer, with the aim of reducing the effects of decoherence on these sites. The dome chain, subsequently proposed by the same group~\cite{Hefei2}, features a parabolic frequency profile designed to reduce the sensitivity of the transfer to noise on all the intermediate qubits. Both chains are constructed by solving an inverse spectral problem: the prescribed spectrum consists of two bands separated by a gap in the zig-zag case and is quadratic in the dome case.

We examine how the two designs suppress the population of the detuned qubits, how accurately effective models describe the resulting dynamics, and at what cost in coupling strengths and transfer times. Our analysis rests on the identification of both chains with known exactly solvable models. The zig-zag chain is associated with the dual $-1$ Hahn polynomials and was introduced by two of us in 2012~\cite{VZdm1H}. The dome chain is the model with a quadratic spectrum introduced by Albanese, Christandl, Datta and Ekert~\cite{ACDE}, whose eigenvectors are expressed in terms of Hahn polynomials. These connections, not made in Refs.~\cite{Hefei,Hefei2}, allow us to elucidate and compare the physical mechanisms underlying the two designs.

\begin{figure*}[!t]
\centering\includegraphics[width=\textwidth]{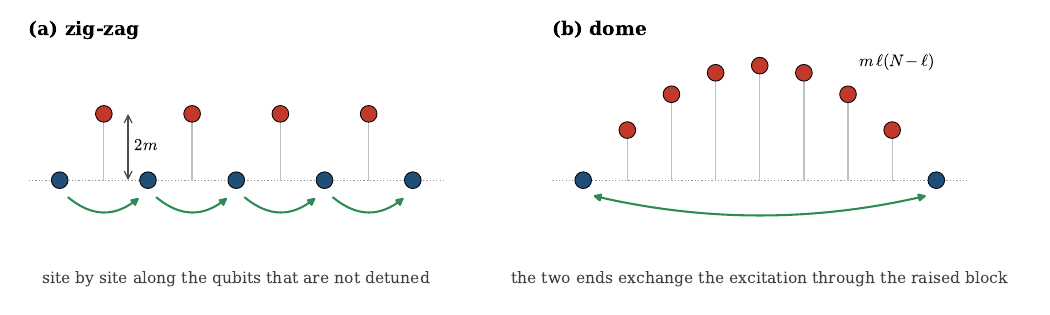}
\caption{Schematic representation of the two chains with nine qubits, drawn at heights corresponding to their frequencies. Blue: qubits at the frequency of the ends; red: detuned qubits. (a) Zig-zag chain: every other qubit is detuned by $2m$, and the excitation propagates along the undetuned sites through virtual transitions. (b) Dome chain: all intermediate qubits are detuned by $m\ell(N-\ell)$, and the two ends exchange the excitation while the intermediate sites remain nearly empty.}
\label{fig:sketch}
\end{figure*}

Both chains are designed to improve the robustness of quantum state transfer by detuning selected qubits. In the spin-chain description, the transition frequency of a qubit corresponds to its local magnetic field, in units where $\hbar=1$. Detuning a qubit thus amounts to changing its local field relative to those of its neighbors. When the resulting energy mismatch $\Delta$ is much larger than the coupling strength $g$, transitions to the detuned qubit are strongly suppressed. Virtual transitions through this qubit nevertheless induce an effective coupling of order $g^2/\Delta$ between its neighbors, while its population remains of order $(g/\Delta)^2$. When several detuned qubits are strongly coupled to one another, the relevant energy mismatch must instead be assessed from the spectrum of the entire block.

The two chains exploit this mechanism in different ways (Fig.~\ref{fig:sketch}). In the zig-zag chain, every other qubit is detuned by the same amount $2m$, where $m$ is the detuning parameter and energies are expressed in units of the coupling scale. In the large-detuning limit, $m\to\infty$, the remaining qubits form an effective Krawtchouk chain along which the excitation propagates. In the dome chain, all intermediate qubits are detuned and form a strongly coupled block. The two ends exchange the excitation through this block as an effective two-level system, much like a particle tunneling between two wells. In both chains, the total population of the detuned sites is suppressed as $1/m$ at fixed chain length, but in the dome chain this suppression extends to all intermediate qubits. As we shall see, the two mechanisms also entail different requirements in terms of coupling strengths and transfer times.

The analytical description of these mechanisms builds on the spectral theory of spin chains with perfect state transfer (PST)~\cite{Bose,Christandl,ACDE,Kay,VZPRA}. The restriction of the XX Hamiltonian to the one-excitation subspace is a Jacobi matrix. Perfect state transfer between the ends at time $T$ occurs if and only if the chain is mirror-symmetric and consecutive eigenvalues differ by odd multiples of $\pi/T$. Moreover, a mirror-symmetric Jacobi matrix is uniquely determined by its spectrum.

Exactly solvable models arise when the spectrum and the associated weights coincide with the orthogonality grid and weights of a known family of orthogonal polynomials. The couplings and fields are then given by the recurrence coefficients. Examples include the Krawtchouk chain~\cite{Christandl,ACDE} with a linear spectrum, the dual Hahn chain~\cite{ACDE} with a quadratic spectrum, the para-Krawtchouk chain~\cite{VZpK} with two interlaced lattices, and the dual $-1$ Hahn chain~\cite{VZdm1H} with two lattices separated by a gap in the regime considered here. The same spectral data govern fractional revival (FR), in which an excitation launched at one end evolves into a superposition supported on the two ends, producing a Bell state when the revival is balanced~\cite{GVZ,Banchi,KayFR}.

After recalling the spectral theory of PST and FR in Sec.~\ref{sec:setup}, we study the zig-zag chain in Sec.~\ref{sec:zz}. Its identification with the dual $-1$ Hahn chain provides exact transfer amplitudes and a complete characterization of the PST conditions. We establish a universal population law for chains with alternating fields and determine the instantaneous and time-averaged populations of the detuned sites. The decomposition into independent two-level systems explains the emergence of the effective Krawtchouk dynamics and allows us to control its accuracy uniformly in time through an exact representation of the lower-band Hamiltonian. We also characterize spectrally the mirror-symmetric chains with alternating fields and prove that they cannot exhibit nontrivial FR between their ends when the number of sites is odd and greater than three. This explains the symmetry-breaking deformation implemented experimentally. Finally, we show that the zig-zag and para-Krawtchouk chains are two regimes of a single spectral family and establish the dynamical restrictions in the intermediate regime of partially overlapping lattices.

Section~\ref{sec:dome} is devoted to the dome chain. Its identification with the dual Hahn chain accounts for the PST and FR conditions reported in Ref.~\cite{Hefei2} and extends them to non-integer detunings. The explicit expressions for the two lowest eigenstates explain their localization at the ends. We establish the effective two-level dynamics for arbitrary chain lengths, with uniform-in-time bounds on the approximation error and on the population of the intermediate sites.

In Sec.~\ref{sec:twoways}, we compare the two mechanisms, their sensitivity to local frequency errors and the trade-offs between population suppression, coupling strengths and transfer times. In Sec.~\ref{sec:2d}, we examine the generation of W states on two-dimensional networks through Cartesian products of chains and show that undeformed zig-zag chains provide an alternative to the experimental construction of a four-qubit W state. The generation of W states on junctions is addressed in two companion papers~\cite{Letter,PRXQ}.

Concluding remarks are offered in Sec.~\ref{sec:concl}. The dual Hahn structure of the zig-zag chain is detailed in Appendix~\ref{app:dualhahn}, while the spectral weights of the two chains and their large-detuning asymptotics are derived in Appendix~\ref{app:weights}.

\section{Mirror-symmetric chains and their spectra}\label{sec:setup}

We first recall the spectral properties of mirror-symmetric spin chains that underlie our analysis.

We consider the XX chain with $N+1$ sites, labeled $\ell=0,\dots,N$, and described by the following Hamiltonian
\begin{equation}\label{eq:H}
H=\frac12\sum_{\ell=0}^{N-1}J_{\ell+1}\big(\sigma^x_\ell\sigma^x_{\ell+1}+\sigma^y_\ell\sigma^y_{\ell+1}\big)+\frac12\sum_{\ell=0}^{N}B_\ell\big(\sigma^z_\ell+1\big),
\end{equation}
where $J_\ell>0$ couples sites $\ell-1$ and $\ell$, $B_\ell$ is the local field at site $\ell$ and $\sigma^x, \sigma^y, \sigma^z$ stand for the Pauli matrices. 

Since $H$ conserves the number of excitations, the one-excitation subspace, spanned by the states $\ket\ell$ in which only the spin at site $\ell$ is up, is invariant under $H$. In this basis, the restriction of $H$ is represented by the Jacobi matrix $J$, with diagonal entries $B_\ell$ and off-diagonal entries $J_\ell$. Following common usage, $J$ with a site index $\ell$ denotes a coupling, and $J$ without one denotes a matrix; superscripts label the matrices of particular chains, as in $J^{\rm zz}$ and $J^{\rm dome}$.

In the language of quantum walks on graphs, $J$ is the adjacency matrix of a weighted path with loops: the couplings are the weights of the edges, and the fields are the weights of the loops, collectively called a potential. Perfect state transfer on such paths has been studied with orthogonal polynomials in Ref.~\cite{KMPPZ}, and the ability of a potential to induce state transfer on graphs in Refs.~\cite{KLYpot,KLYpgst}.

The eigenvalues $\lambda_0<\dots<\lambda_N$ of $J$ are simple and the components of its normalized eigenvectors can be written as
\begin{equation}
\langle\ell|\lambda_s\rangle=\sqrt{w_s}\,\chi_\ell(\lambda_s),
\end{equation}
where the polynomials $\chi_\ell(x)$ satisfy the three-term recurrence relation
\begin{equation}
x\chi_\ell(x)=J_{\ell+1}\chi_{\ell+1}(x)
+B_\ell\chi_\ell(x)+J_\ell\chi_{\ell-1}(x),
\end{equation}
with $\chi_{-1}=0$ and $\chi_0=1$. The spectral weights $w_s=|\langle0|\lambda_s\rangle|^2$ sum to one  and enter the orthogonality relation
\begin{equation}
\sum_{s=0}^N w_s\chi_\ell(\lambda_s)\chi_k(\lambda_s)
=\delta_{\ell k},
\end{equation}
which follows from the orthonormality of the site basis $\{\ket\ell\}$ and the completeness of the orthonormal eigenbasis $\{\ket{\lambda_s}\}$.

The corresponding monic polynomials $P_\ell=J_1\cdots J_\ell\,\chi_\ell$ satisfy
\begin{equation}
P_{\ell+1}(x)=(x-B_\ell)P_\ell(x)-J_\ell^2P_{\ell-1}(x),
\end{equation}
with $P_0=1$ and $P_{-1}=0$. In particular, $P_{N+1}(x)=\prod_{s=0}^N(x-\lambda_s)$ is the characteristic polynomial of $J$.

The spectral decomposition of $J$ gives the transition amplitude from site $\ell$ to site $k$ at time $t$:
\begin{equation}\label{eq:f}
f_{\ell k}(t)=\bra k\e^{-\ii tJ}\ket\ell
=\sum_{s=0}^N w_s\,\chi_\ell(\lambda_s)\chi_k(\lambda_s)\,\e^{-\ii\lambda_st}.
\end{equation}

Mirror symmetry,
\begin{equation}
J_\ell=J_{N+1-\ell},\qquad B_\ell=B_{N-\ell},
\end{equation}
amounts to the commutation of $J$ with the reflection operator $\Rf\ket\ell=\ket{N-\ell}$. Since the spectrum is simple, each eigenvector is either symmetric or antisymmetric under reflection, and hence $\chi_N(\lambda_s)=\pm1$. The interlacing of the zeros of $P_N$ and $P_{N+1}$ fixes the signs:
\begin{equation}\label{eq:parity}
\chi_N(\lambda_s)=(-1)^{N+s}.
\end{equation}
This sign is the reflection parity of the eigenvector: $\Rf\ket{\lambda_s}=(-1)^{N+s}\ket{\lambda_s}$. Conversely, the condition~\eqref{eq:parity} implies mirror symmetry~\cite{VZPRA}.

The Christoffel--Darboux formula gives the spectral weights
\begin{equation}
w_s=\frac{h_N}{P_N(\lambda_s)P'_{N+1}(\lambda_s)},
\qquad h_N=J_1^2\cdots J_N^2.
\end{equation}
Since $P_N=\sqrt{h_N}\,\chi_N$, mirror symmetry yields
\begin{equation}\label{eq:w}
w_s=\frac{\sqrt{h_N}}{|P'_{N+1}(\lambda_s)|},
\end{equation}
with $\sqrt{h_N}$ fixed by the normalization $\sum_s w_s=1$. The spectral weights are thus entirely determined by the spectrum.

The spectrum also determines $P_{N+1}$ and, by interpolation from $P_N(\lambda_s)=(-1)^{N+s}\sqrt{h_N}$, the polynomial $P_N$. Applying the Euclidean algorithm to these two polynomials yields the recurrence coefficients and hence the couplings and fields~\cite{VZPRA,Gladwell}. A mirror-symmetric Jacobi matrix with positive couplings is therefore uniquely determined by its spectrum. Conversely, every set of $N+1$ distinct real numbers is the spectrum of such a matrix. This uniqueness is central to our analysis.

Perfect state transfer (PST) from site $0$ to site $N$ at time $T$ occurs when
\begin{equation}
\e^{-\ii TJ}\ket0=\e^{\ii\phi}\ket N.
\end{equation}
This requires mirror symmetry and, in view of the reflection parity of the eigenvectors, is then equivalent to the phase condition
\begin{equation}\label{eq:pst}
\e^{-\ii T\lambda_s}=\e^{\ii\phi}(-1)^{N+s}.
\end{equation}
Thus PST occurs if and only if the chain is mirror-symmetric and consecutive eigenvalues differ by odd multiples of $\pi/T$~\cite{Kay,VZPRA}.

Fractional revival at the two ends corresponds to
\begin{equation}\label{eq:frdef}
\e^{-\ii TJ}\ket0=\zeta_0\ket0+\zeta_N\ket N,
\end{equation}
with $|\zeta_0|^2+|\zeta_N|^2=1$. PST is the case $\zeta_0=0$, and $\zeta_N=0$ is a complete return of the excitation; we call the revival nontrivial when $\zeta_0\zeta_N\neq0$. For a mirror-symmetric chain, the corresponding phase condition is~\cite{GVZ}
\begin{equation}\label{eq:fr}
\e^{-\ii T\lambda_s}=\zeta_0+(-1)^{N+s}\zeta_N.
\end{equation}
The eigenvalues with symmetric eigenvectors and those with antisymmetric eigenvectors must therefore lie on two lattices of spacing $2\pi/T$. The phases associated with these two lattices determine the revival amplitudes $\zeta_0$ and $\zeta_N$. A balanced revival, with $|\zeta_0|=|\zeta_N|=1/\sqrt{2}$, produces a Bell state between the ends.

Throughout, energies are expressed in units of the coupling scale $\Jc$ used in Refs.~\cite{Hefei,Hefei2}, set in sans-serif to distinguish it from the Jacobi matrix $J$ and the couplings $J_\ell$, 
and times in units of $1/\Jc$.

\section{The zig-zag chain}\label{sec:zz}

We begin with the zig-zag chain and establish its connection with the dual $-1$ Hahn polynomials. This identification will allow us to obtain its spectral properties and transfer amplitudes in closed form and to investigate the effects of the alternating fields.

\subsection{Couplings, fields and spectrum}\label{sec:zzdef}

The couplings of the zig-zag chain are conveniently expressed in terms of the $\mu$-numbers~\cite{TVZ,VZdm1H},
\begin{equation}\label{eq:mu}
[\ell]_\mu=\ell+\mu\big(1-(-1)^\ell\big),
\end{equation}
which equal $\ell$ for even $\ell$ and $\ell+2\mu$ for odd $\ell$.

Wang \emph{et al.}~\cite{Hefei} consider a chain of an odd number $N_W$ of qubits, labeled $n=1,\dots,N_W$. In terms of the $\mu$-numbers, the frequencies, which play the
role of the local fields, and couplings given in their Eqs.~(7)--(9) read
\begin{equation}\label{eq:wang}
\begin{aligned}
&\omega_n=m\big(1+(-1)^n\big)\Jc,\\
&J_n=\frac{\Jc}{2}\sqrt{[n]_m[N_W-n]_m},
\end{aligned}
\end{equation}
where $m$ is a non-negative integer and $J_n$ couples qubits $n$ and $n+1$. The name zig-zag refers to the alternating profile of the local magnetic fields, with $m$ playing the role of the detuning parameter.

Setting $N=N_W-1=2K$, relabeling the sites by $\ell=n-1$ and taking $\Jc$ as the unit of energy, we obtain
\begin{equation}\label{eq:zz}
\begin{gathered}
B_\ell=m\big(1-(-1)^\ell\big),\qquad \ell=0,\dots,N,\\
J_\ell^2=\tfrac14[\ell]_m[N+1-\ell]_m,\qquad \ell=1,\dots,N.
\end{gathered}
\end{equation}
The spectrum prescribed in Ref.~\cite{Hefei} is
\begin{equation}\label{eq:spec}
\Lambda_m=\{-K,-K+1,\dots,0\}\cup\{2m+1,2m+2,\dots,2m+K\}.
\end{equation}
It consists of two spectral bands of unit spacing: a lower band with $K+1$ levels and an upper band with $K$ levels, separated by a gap of width $2m+1$. The couplings and fields are shown in Fig.~\ref{fig:zz}(a,b).

In our conventions, the fields vanish on the even sites and are equal to $2m$ on the odd sites. Although $m$ is taken to be a non-negative integer in Ref.~\cite{Hefei}, Eqs.~\eqref{eq:zz} define a mirror-symmetric Jacobi matrix with positive couplings for any real $m>-\tfrac12$. We shall consider this more general parameter range. Throughout this section, $N=2K$ is even unless stated otherwise.

For a positive integer $m$, the spectrum of the zig-zag chain is obtained from the linear spectrum $\{-K,-K+1,\dots,2m+K\}$ of a Krawtchouk chain with $N+2m+1$ sites and uniform field $m$ by removing the $2m$ consecutive levels $1,\dots,2m$. This spectral surgery~\cite{surgery} preserves perfect state transfer at $\tau=\pi$, since the resulting gap $2m+1$ is odd and all other spacings remain unchanged. Spectral surgery was introduced in Ref.~\cite{VZPRA}, where removing central levels of the linear spectrum gives dual $-1$ Hahn chains with an even number of sites. The chains obtained in this way also exhibit early state exclusion when they have at least four sites: their return amplitude vanishes before the transfer time~\cite{BCDFZ}. The return amplitude of a semi-infinite chain with perfect return, associated with Stieltjes--Carlitz polynomials, is the elliptic function $\mathrm{cn}$, which also vanishes at equally spaced times~\cite{GVZbd}.

\subsection{Identification with the dual \texorpdfstring{$-1$}{-1} Hahn chain}\label{sec:zzid}

The dual $-1$ Hahn polynomials $R_n(x;\alpha,\beta,N)$ were introduced in Ref.~\cite{TVZ} as a $q\to-1$ limit of the dual $q$-Hahn polynomials. They also arise as Clebsch--Gordan coefficients of the algebra $sl_{-1}(2)$, which encompasses the Lie superalgebra $\mathfrak{osp}(1|2)$~\cite{TVZsl}.

For even $N$, the monic dual $-1$ Hahn polynomials satisfy the three-term recurrence relation
\begin{equation}\label{eq:rec}
xR_n(x)=R_{n+1}(x)+b_nR_n(x)+u_nR_{n-1}(x),
\end{equation}
with the recurrence coefficients
\begin{equation}\label{eq:recab}
\begin{aligned}
u_n&=4[n]_\xi[N-n+1]_\eta,\\
b_n&=2\big([n]_\xi+[N-n]_\eta\big)+1-\alpha-\beta,
\end{aligned}
\end{equation}
where
\begin{equation}\label{eq:xieta}
\xi=\tfrac12(\beta-N-1),\qquad
\eta=\tfrac12(\alpha-N-1).
\end{equation}
They are orthogonal on the Bannai--Ito grid~\cite{BannaiIto,TVZBI}
\begin{equation}\label{eq:grid}
x_s=\begin{cases}
-\alpha-\beta+2s+1, & s\ \text{even},\\
\alpha+\beta-2s-1, & s\ \text{odd},
\end{cases}
\end{equation}
with $s=0,\dots,N$. The orthogonality weights are given in Refs.~\cite{TVZ,VZdm1H} and are positive for $\alpha,\beta>N$.

The associated Jacobi matrix, with diagonal entries $b_n$ and off-diagonal entries $\sqrt{u_n}$, is mirror-symmetric if and only if $\alpha=\beta$. In this case, the recurrence coefficients reduce to
\begin{equation}\label{eq:VZ46}
\begin{aligned}
u_n&=4[n]_\xi[N-n+1]_\xi,\\
b_n&=4\xi(-1)^{n+1}-1,
\end{aligned}
\end{equation}
where $\xi=\tfrac12(\alpha-N-1)$. These coefficients define the dual $-1$ Hahn chain introduced in Ref.~\cite{VZdm1H} in the study of PST.

The identification with the zig-zag chain now follows directly from a comparison of the recurrence coefficients. Setting $\xi=m$, that is,
\begin{equation}\label{eq:alpham}
\alpha=\beta=N+1+2m,
\end{equation}
we find
\begin{equation}\label{eq:dict}
u_n=16J_n^2,\qquad b_n=4B_n-4m-1.
\end{equation}
The Jacobi matrix of the dual $-1$ Hahn polynomials is therefore $4J-(4m+1)\id$, where $J$ is the Jacobi matrix of the
zig-zag chain~\eqref{eq:zz}, that is, of the chain of Ref.~\cite{Hefei} in our
labeling and units. Thus, the zig-zag chain is the dual $-1$ Hahn chain, up to an affine change of the energy. The orthonormal polynomials of the zig-zag chain are accordingly
\begin{equation}\label{eq:chi}
\chi_n(\lambda)=\frac{R_n(4\lambda-4m-1;\alpha,\alpha,N)}{\sqrt{u_1\cdots u_n}}.
\end{equation}

Under the affine transformation $x=4\lambda-4m-1$, the points of the Bannai--Ito grid~\eqref{eq:grid} become
\begin{equation}\label{eq:gridlambda}
\begin{aligned}
\lambda(x_{2s})&=-K+s, & s&=0,\dots,K,\\
\lambda(x_{2s+1})&=2m+K-s, & s&=0,\dots,K-1.
\end{aligned}
\end{equation}
We thus recover the two bands of the zig-zag spectrum~\eqref{eq:spec}.

This identification establishes, for every odd number of qubits, that the frequencies and couplings~\eqref{eq:wang}, obtained in Ref.~\cite{Hefei} by the inverse eigenvalue method, have the spectrum~\eqref{eq:spec}.

\subsection{Perfect state transfer}\label{sec:zzpst}

The conditions for PST follow directly from the zig-zag spectrum~\eqref{eq:spec}. The unit spacing of the eigenvalues in the lower band requires the transfer time to be an odd multiple of $\pi$, $\tau=(2r+1)\pi$. Across the gap between the two bands, the phase condition~\eqref{eq:pst} requires
\begin{equation}\label{eq:gapphase}
\e^{-\ii\tau(2m+1)}=-1,
\end{equation}
or equivalently $(2r+1)(2m+1)=2r'+1$, with $r$ and $r'$ non-negative integers.

Hence the zig-zag chain with $m>-\tfrac12$ exhibits PST if and only if
\begin{equation}\label{eq:zzpst}
2m+1=\frac{M_1}{M_2},
\end{equation}
where $M_1$ and $M_2$ are positive coprime odd integers. The shortest transfer time is then
\begin{equation}\label{eq:zztau}
\tau=M_2\pi.
\end{equation}
This is the condition $\alpha=N+M_1/M_2$ derived in Ref.~\cite{VZdm1H}, expressed in the experimental parametrization. The integer values of $m$ considered in Ref.~\cite{Hefei} correspond to $M_2=1$, with a transfer time $\pi/\Jc$ in physical units. Non-integer values of $m$ can also yield PST, at the expense of a longer transfer time.

If $2m+1=p/q$ is rational, with $p$ and $q$ coprime and either one even, the evolution is periodic with period $2\pi q$. Since PST is excluded, the maximum transfer probability is strictly smaller than unity.

If $2m+1$ is irrational, the times $\tau=n\pi$ with $n$ odd satisfy the phase condition within the bands. By the density of irrational rotations, the phase
\begin{equation}\label{eq:irr}
\e^{-\ii\tau(2m+1)}=-\e^{-2\pi\ii nm}
\end{equation}
comes arbitrarily close to $-1$ for suitable odd integers $n$. The phase condition across the gap can thus be satisfied with arbitrary accuracy. The chain then exhibits pretty good state transfer~\cite{GKSS}, also called almost perfect state transfer~\cite{VZapst}: the transfer probability comes arbitrarily close to unity without ever reaching it. The density argument, a special case of Kronecker's approximation theorem, does not give the time needed for the transfer probability to come within a prescribed distance of unity: this time depends on how well $m$ is approximated by fractions with odd denominators. In a uniform chain of any length, equal fields on the two end sites also induce pretty good state transfer between them when their value, in units of the coupling, is transcendental~\cite{KLYpgst}.

\begin{figure*}[t]
\centering\includegraphics[width=\textwidth]{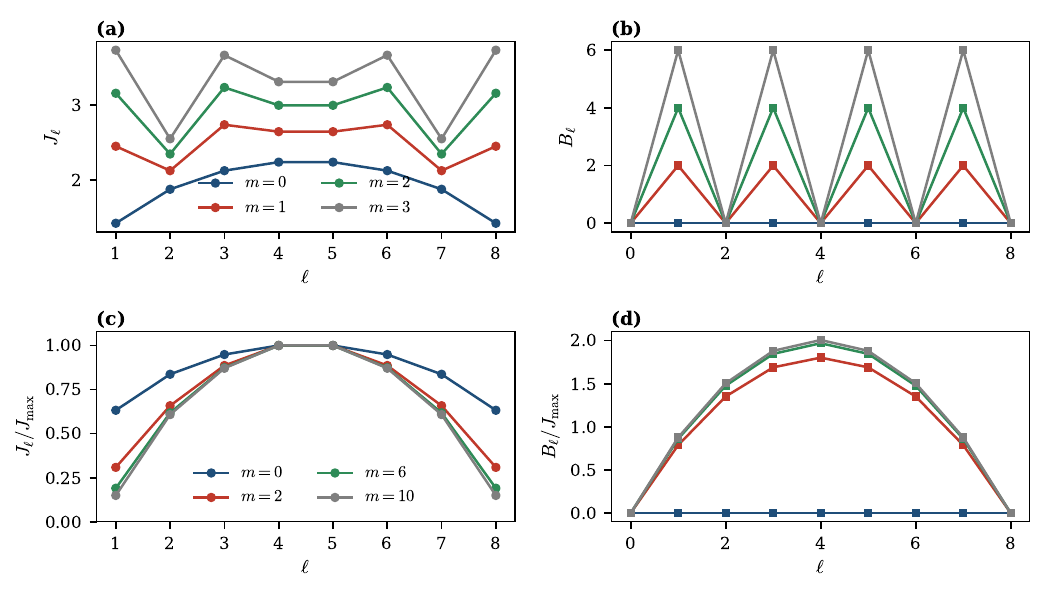}
\caption{(a) Couplings and (b) fields of the zig-zag chain~\eqref{eq:zz} with $N=8$ (nine qubits) for $m=0,1,2,3$, in units of $\Jc$; $m=0$ is the Krawtchouk chain. (c) Couplings and (d) fields of the dome chain~\eqref{eq:dome} with nine qubits for $m=0,2,6,10$, in units of the largest coupling.}
\label{fig:zz}
\end{figure*}

\subsection{Spectral weights and transfer amplitudes}\label{sec:zzamp}

The spectral weights of the zig-zag chain are the normalized orthogonality weights of the dual $-1$ Hahn polynomials with $\alpha=\beta=2K+1+2m$~\cite{TVZ,VZdm1H}. We denote by $w(\lambda)$ the weight associated with the eigenvalue $\lambda$. Using the Pochhammer symbol $(a)_s=a(a+1)\cdots(a+s-1)$ and the falling factorial $\ff as=(-1)^s(-a)_s$, the weights of the lower and upper bands are respectively given by
\begin{equation}\label{eq:wzz}
\begin{aligned}
w(-K+s)&=\frac1{\mathcal N}\binom Ks\frac{\ff{(2K+2m)}s}{\ff{(K+2m)}s},\\
w(2m+K-s)&=\frac1{\mathcal N}\frac{K!}{s!\,(K-1-s)!}\frac{\ff{(2K+2m)}s}{\ff{(K+2m)}{s+1}},
\end{aligned}
\end{equation}
with $s=0,\dots,K$ and $s=0,\dots,K-1$, respectively. The normalization constant is
\begin{equation}\label{eq:norm}
\mathcal N=\frac{4^K(m+1)_K}{(2m+1)_K}=\frac{(K+2m+1)_K}{(m+\frac12)_K}.
\end{equation}
Both the weights and their normalization follow directly from Eq.~\eqref{eq:w} and the couplings~\eqref{eq:zz}, as shown in Appendix~\ref{app:wzz}.

In the ordered spectrum, the eigenvalues $-K+s$ and $2m+K-s$ have indices $s$ and $2K-s$, respectively. Their eigenvectors thus have the same reflection parity $(-1)^s$. The transfer amplitude between the ends follows from Eq.~\eqref{eq:f}:
\begin{equation}\label{eq:f0N}
\begin{split}
f_{0N}(t)={}&\sum_{s=0}^K(-1)^s\,w(-K+s)\,\e^{\ii(K-s)t}\\
&+\sum_{s=0}^{K-1}(-1)^s\,w(2m+K-s)\,\e^{-\ii(2m+K-s)t}.
\end{split}
\end{equation}
The return amplitude $f_{00}(t)$ is obtained by omitting the factors $(-1)^s$.

Let $W_-$ and $W_+$ be the total spectral weights of the lower and upper bands,
\begin{equation}\label{eq:Wpm}
W_-=\sum_{s=0}^Kw(-K+s),\qquad W_+=1-W_-.
\end{equation}
At $t=\pi$, the contributions from each band add coherently, with a relative phase $\e^{-2\pi\ii m}$ between the two bands:
\begin{equation}\label{eq:f0Npi}
f_{0N}(\pi)=(-1)^K\big(W_-+\e^{-2\pi\ii m}W_+\big).
\end{equation}
The transfer probability is therefore
\begin{equation}\label{eq:fpi}
|f_{0N}(\pi)|^2=1-4W_-W_+\sin^2(\pi m).
\end{equation}
The departure from PST at $t=\pi$ is thus governed by the relative phase and the total spectral weights of the two bands. While PST at $t=\pi$ requires integer $m$, Eq.~\eqref{eq:fpi} quantifies the departure from perfect transfer for non-integer values of the detuning parameter. As we shall see below, $W_+$ tends to zero in the large-detuning limit, so that the transfer probability at $t=\pi$ approaches unity irrespective of the arithmetic nature of $m$.

For the three-qubit chain ($K=1$), the spectral weights reduce to
\begin{equation}
\begin{aligned}
w(-1)&=\frac{2m+1}{4(m+1)},\\
w(0)&=\frac12,\\
w(2m+1)&=\frac{1}{4(m+1)}.
\end{aligned}
\end{equation}
Hence $W_-=(4m+3)/(4m+4)$ and $W_+=1/(4m+4)$. The transfer probability obtained from Eq.~\eqref{eq:f0N} reproduces Eq.~(12) of Ref.~\cite{Hefei} at all times. As $m$ increases, the weight of the upper band vanishes, while the two levels of the lower band acquire equal weights, anticipating the effective Krawtchouk chain discussed below.

The transfer amplitudes between arbitrary sites are similarly obtained from Eq.~\eqref{eq:f} using the polynomials~\eqref{eq:chi}, whose hypergeometric expressions are given in Ref.~\cite{TVZ}. Figure~\ref{fig:supp}(b) illustrates the dependence of the transfer probability at $t=\pi$ on the detuning parameter $m$.

\subsection{Sublattice structure and population suppression}\label{sec:structure}

The alternating fields of the zig-zag chain give rise to a bipartite structure that provides insight into its dynamics. Some of its consequences are independent of the choice of couplings, while others follow from the connection with the dual $-1$ Hahn polynomials. We shall exploit this structure to determine the population of the detuned sites and to describe the effective dynamics in the large-detuning limit.

\subsubsection{Sublattice decomposition}\label{sec:sublattice}

Let $A$ denote the Jacobi matrix with the couplings of the zig-zag chain~\eqref{eq:zz} and vanishing fields, and introduce the diagonal matrix $Z$ defined by
\[
Z\ket\ell=(-1)^\ell\ket\ell.
\]
The Hamiltonian in the one-excitation subspace reads
\begin{equation}\label{eq:JAZ}
J=A+m(\id-Z).
\end{equation}
Since $A$ connects only sites of opposite parity, it anticommutes with $Z$:
\begin{equation}
ZA=-AZ.
\end{equation}
Using this relation and $Z^2=\id$, we obtain
\begin{equation}\label{eq:square}
(J-m\id)^2=A^2+m^2\id.
\end{equation}
While $A$ exchanges the even and odd sublattices, $A^2$ preserves them. The square of the shifted Hamiltonian is therefore block diagonal with respect to the two sublattices.

To make this structure explicit, we reorder the site basis by listing the even sites first and the odd sites second. In this basis,
\begin{equation}\label{eq:Ablocks}
A=\begin{pmatrix}
0&A_{eo}\\
A_{oe}&0
\end{pmatrix},\qquad
J=\begin{pmatrix}
0&A_{eo}\\
A_{oe}&2m\id
\end{pmatrix},
\end{equation}
where $A_{eo}=A_{oe}^{\mathsf T}$. For $N=2K$, the even and odd sublattices contain $K+1$ and $K$ sites, respectively, and $A_{eo}$ is a $(K+1)\times K$ matrix. For instance, for a five-site chain,
\[
A_{eo}=\begin{pmatrix}
J_1&0\\
J_2&J_3\\
0&J_4
\end{pmatrix}.
\]
Squaring $A$ gives
\begin{equation}
A^2=\begin{pmatrix}
M_e&0\\
0&M_o
\end{pmatrix},
\end{equation}
where
\begin{equation}
M_e=A_{eo}A_{oe},\qquad
M_o=A_{oe}A_{eo}.
\end{equation}
Both $M_e$ and $M_o$ are Jacobi matrices. Their off-diagonal entries are products of consecutive couplings of the original chain, reflecting the fact that two successive transitions connect sites of the same parity.

Several spectral properties follow immediately. Since $A^2$ is positive semidefinite, Eq.~\eqref{eq:square} implies that every eigenvalue $\lambda$ of $J$ satisfies
\begin{equation}
(\lambda-m)^2\geq m^2.
\end{equation}
There are therefore no eigenvalues strictly between $0$ and $2m$. The existence of a spectral gap for $m\neq0$ is thus a general consequence of the alternating fields, independently of the choice of couplings.

Furthermore, the two blocks $M_e$ and $M_o$ have the same nonzero eigenvalues. Indeed, if $u$ is a normalized eigenvector of $M_e$ with eigenvalue $y>0$, then
\[
M_o(A_{oe}u)=y(A_{oe}u).
\]
The vector
\[
v=\frac{A_{oe}u}{\sqrt y}
\]
is consequently a normalized eigenvector of $M_o$ with the same eigenvalue. Since the two sublattices differ in size by one site and all the couplings are nonzero, $M_e$ has in addition a single zero mode.

Embedding $u$ and $v$ in the full one-excitation space, the subspace they span is invariant under $J$. In the basis $(u,v)$, the restriction of $J$ to this subspace is
\begin{equation}\label{eq:modeblock}
\begin{pmatrix}
0&\sqrt y\\
\sqrt y&2m
\end{pmatrix}.
\end{equation}
Its eigenvalues are
\begin{equation}
\lambda_\pm=m\pm\sqrt{m^2+y}.
\end{equation}
Each nonzero eigenvalue of the sublattice matrices thus gives rise to a pair of eigenvalues of $J$ symmetric about $m$. The zero mode of $M_e$ is also a zero mode of $J$ and has no partner on the odd sublattice. The relation between the eigenvalues of $J$ and those of $A^2$ is
\begin{equation}\label{eq:y}
y=\lambda(\lambda-2m).
\end{equation}

For the specific couplings of the zig-zag chain, the two sublattice matrices $M_e$ and $M_o$ are associated with dual Hahn polynomials. Recall that the dual Hahn polynomials $R_k(y;\gamma,\gamma,N')$ with equal parameters are orthogonal on the quadratic grid $y(x)=x(x+2\gamma+1)$, $x=0,\dots,N'$~\cite{KLS}. More precisely, $M_e$ is the Jacobi matrix of the dual Hahn polynomials with $\gamma=m-\tfrac12$ and $N'=K$, while $M_o$ is that of the dual Hahn polynomials with $\gamma=m+\tfrac12$ and $N'=K-1$, shifted by $2m+1$. The identification is established in Appendix~\ref{app:blocks}.

The two matrices thus have the common eigenvalues
\begin{equation}\label{eq:yk}
y_k=k(k+2m),\qquad k=1,\dots,K,
\end{equation}
and $M_e$ has in addition the eigenvalue $y_0=0$. Through the quadratic transformation~\eqref{eq:y}, each nonzero eigenvalue $y_k$ gives rise to the pair
\begin{equation}\label{eq:pair}
\lambda_-=-k,\qquad \lambda_+=2m+k,
\end{equation}
and the zero mode to the eigenvalue $0$. Together, they make up the spectrum~\eqref{eq:spec}. The two spectral bands of the zig-zag chain are thus the two branches $\lambda_\pm=m\pm\sqrt{m^2+y}$ of the inverse of the quadratic map~\eqref{eq:y}, evaluated on the dual Hahn spectrum.

At the level of orthogonal polynomials, the sublattice decomposition corresponds to the quadratic factorization of the dual $-1$ Hahn polynomials into two families of dual Hahn polynomials related by a Christoffel transformation~\cite{TVZ}. This connection is discussed in Appendix~\ref{app:dualhahn}.

\subsubsection{A universal population law}\label{sec:poplaw}

The anticommutation relation between $A$ and $Z$ has another consequence: it determines the population of the two sublattices in any eigenstate of $J$, without requiring the explicit knowledge of its components.

Indeed, using $J-m\id=A-mZ$, $\{A,Z\}=0$ and $Z^2=\id$, we obtain
\begin{equation}\label{eq:anticomm}
\{J-m\id,Z\}=-2m\id,
\end{equation}
where $\{X,Y\}=XY+YX$ denotes the anticommutator. Taking the expectation value of this identity in a normalized eigenstate $\ket{\lambda}$ of $J$ gives
\begin{equation}
(\lambda-m)\bra{\lambda}Z\ket{\lambda}=-m.
\end{equation}

Let $p(\lambda)$ denote the total population of the odd sites in this eigenstate,
\begin{equation}
p(\lambda)=\sum_{\ell\,\mathrm{odd}}
|\langle\ell|\lambda\rangle|^2.
\end{equation}
Since $Z$ takes the value $+1$ on the even sites and $-1$ on the odd sites, its expectation value measures the population imbalance between the two sublattices:
\begin{equation}
\bra{\lambda}Z\ket{\lambda}
=1-2p(\lambda).
\end{equation}
It follows that
\begin{equation}\label{eq:supp}
p(\lambda)=\frac{\lambda}{2(\lambda-m)}.
\end{equation}
For $m\neq0$, this expression is well defined since $\lambda=m$ is excluded by the spectral gap established above.

This population law holds for any $m\neq0$ and any chain with alternating fields $0$ and $2m$, regardless of its length, couplings or mirror symmetry. In particular, it remains valid for the isospectrally deformed zig-zag chain discussed in Sec.~\ref{sec:alt}.

\begin{figure*}[t]
\centering\includegraphics[width=\textwidth]{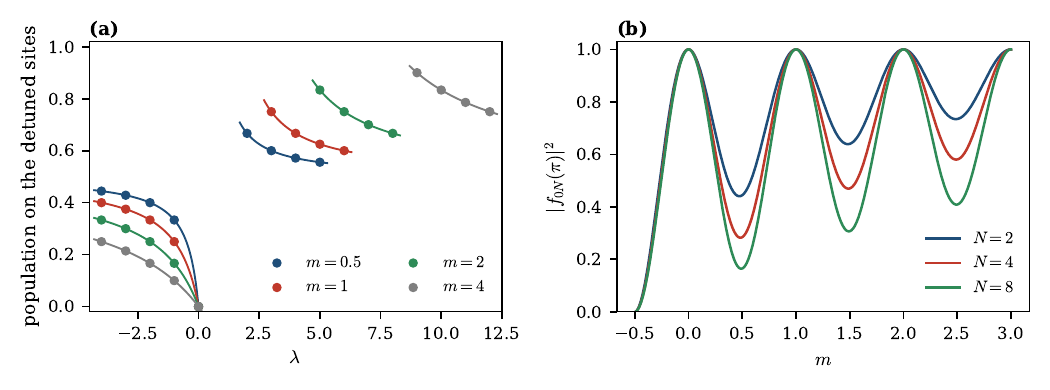}
\caption{(a) Population $p(\lambda)$ of the eigenvectors of the zig-zag chain on the detuned sites, for $N=8$ and $m=\tfrac12,1,2,4$: the points are obtained by numerical diagonalization and the curves are the law~\eqref{eq:supp}, drawn over the two bands. (b) Probability of transfer between the ends at $t=\pi$, Eq.~\eqref{eq:fpi}, as a function of $m$ for $N=2,4,8$.}
\label{fig:supp}
\end{figure*}

For the zig-zag chain, the exact spectrum allows us to evaluate the populations in the two bands explicitly:
\begin{equation}\label{eq:suppbands}
\begin{aligned}
p(-k)&=\frac{k}{2(m+k)},\\
p(2m+k)&=\frac{2m+k}{2(m+k)},
\end{aligned}
\end{equation}
with $k=1,\dots,K$ [Fig.~\ref{fig:supp}(a)]. The populations of the two eigenstates associated with the same eigenvalue $y_k$ of the sublattice matrices are complementary,
\begin{equation}
p(-k)+p(2m+k)=1.
\end{equation}
The zero mode, on the other hand, is entirely supported on the even sublattice.

For positive $m$, the eigenstates of the lower band have a smaller population on the detuned sites than on the undetuned ones, while the opposite holds for the eigenstates of the upper band. In the large-detuning limit, $m\to\infty$,
\begin{equation}
\begin{aligned}
p(-k)&=\frac{k}{2m}+O(m^{-2}),\\
p(2m+k)&=1-\frac{k}{2m}+O(m^{-2}),
\end{aligned}
\end{equation}
so that the eigenstates of the two bands become increasingly localized on their respective sublattices.

To understand the suppression of the population of the detuned sites during the transfer, it remains to determine how these eigenstates contribute to the evolution of an excitation initially localized at one end of the chain.

\subsubsection{Time evolution and population suppression}\label{sec:timeevol}

Consider an excitation initially localized at site $0$. Although the eigenstates of the upper band are predominantly supported on the detuned sites for large $m$, their contribution to the initial state is small. To quantify this effect and determine the population of the detuned sites during the evolution, we exploit the decomposition of $J$ into two-dimensional invariant subspaces established above.

Let $u_k$, $k=0,\dots,K$, be an orthonormal basis of eigenvectors of the even block $M_e$, with eigenvalues $y_k=k(k+2m)$. For $k\geq1$, the corresponding normalized eigenvectors of the odd block are
\[
v_k=\frac{A_{oe}u_k}{\sqrt{y_k}}.
\]
We regard $u_k$ and $v_k$ as vectors in the full one-excitation space, supported on the even and odd sublattices, respectively.

The initial state can be expanded as
\begin{equation}
\ket0=\sum_{k=0}^K c_k u_k,
\qquad c_k=\langle u_k|0\rangle.
\end{equation}
We introduce the spectral weights of the even block,
\begin{equation}\label{eq:rho}
\rho_k=|c_k|^2,\qquad \sum_{k=0}^K\rho_k=1.
\end{equation}

The mode $u_0$ is a zero mode of $J$ and hence does not evolve. For $k\geq1$, the dynamics in the subspace spanned by $u_k$ and $v_k$ is governed by the two-level Hamiltonian
\begin{equation}\label{eq:twolevel}
H_k=
\begin{pmatrix}
0&\sqrt{y_k}\\
\sqrt{y_k}&2m
\end{pmatrix}.
\end{equation}
Since
\[
(H_k-m\id)^2=(m+k)^2\id,
\]
its evolution operator is readily obtained:
\begin{equation}
\begin{aligned}
\e^{-\ii tH_k}=\e^{-\ii mt}\bigg[
&\cos((m+k)t)\id\\
&-\ii\frac{H_k-m\id}{m+k}
\sin((m+k)t)\bigg].
\end{aligned}
\end{equation}
The transition amplitude from the even mode $u_k$ to the odd mode $v_k$ is therefore
\begin{equation}
\langle v_k|\e^{-\ii tJ}|u_k\rangle
=-\ii\e^{-\ii mt}\frac{\sqrt{y_k}}{m+k}
\sin((m+k)t).
\end{equation}

Since the odd modes $v_k$ are orthonormal, their contributions to the total population of the odd sublattice add without interference. Hence
\begin{equation}\label{eq:Poddrho}
P_{\rm det}(t)=
\sum_{k=1}^K\rho_k
\frac{k(k+2m)}{(m+k)^2}
\sin^2((m+k)t).
\end{equation}
This expression gives the population of the detuned sites at all times.

To relate the weights $\rho_k$ to the spectral weights of the zig-zag chain, we write the two normalized eigenvectors of $H_k$ as
\begin{equation}
\begin{aligned}
\ket{-k}&=\sqrt{a_k}\,u_k-\sqrt{b_k}\,v_k,\\
\ket{2m+k}&=\sqrt{b_k}\,u_k+\sqrt{a_k}\,v_k,
\end{aligned}
\end{equation}
where
\begin{equation}
a_k=\frac{2m+k}{2(m+k)},\qquad
b_k=\frac{k}{2(m+k)}.
\end{equation}
These coefficients are consistent with the population law~\eqref{eq:suppbands}. Since $\ket0$ belongs to the even sublattice, taking its overlap with the two eigenvectors gives
\begin{equation}\label{eq:wrho}
w(-k)=a_k\rho_k,\qquad
w(2m+k)=b_k\rho_k.
\end{equation}
In particular, $\rho_k=w(-k)+w(2m+k)$ for $k\geq1$, and $\rho_0=w(0)$.

Substituting the second relation~\eqref{eq:wrho} into Eq.~\eqref{eq:Poddrho}, we obtain
\begin{equation}\label{eq:Podd}
\begin{aligned}
P_{\rm det}(t)
={}&2\sum_{k=1}^K w(2m+k)
\frac{2m+k}{m+k}\\
&\qquad\times\sin^2((m+k)t)\\
\leq{}&4W_+,
\end{aligned}
\end{equation}
where $W_+$ is the total spectral weight of the upper band, defined in Eq.~\eqref{eq:Wpm}. The inequality follows from $(2m+k)/(m+k)\leq2$ and holds uniformly in time for $m>0$.

The time-averaged population is obtained by replacing each squared sine in Eq.~\eqref{eq:Poddrho} by its mean value $1/2$:
\begin{equation}\label{eq:Pavgrho}
\overline P_{\rm det}=
\frac12\sum_{k=1}^K\rho_k
\frac{k(k+2m)}{(m+k)^2}.
\end{equation}
Equivalently, since the spectrum of $J$ is simple, the off-diagonal contributions in the eigenbasis of $J$ vanish upon time averaging, leaving
\begin{equation}\label{eq:Pavg}
\overline P_{\rm det}
=\sum_{\lambda\in\Lambda_m}w(\lambda)p(\lambda).
\end{equation}
The equivalence of the two expressions follows directly from Eqs.~\eqref{eq:suppbands} and~\eqref{eq:wrho}.

We now examine the large-detuning regime. The asymptotic behavior of $W_+$ and $\overline P_{\rm det}$ can be derived without using the explicit expressions~\eqref{eq:wzz} for the spectral weights. Indeed, the first moment of the spectral measure of $M_e$ at site $0$ is
\begin{equation}\label{eq:moment}
\sum_{k=0}^K\rho_k y_k
=\bra0 M_e\ket0=J_1^2.
\end{equation}
Using $y_k=k(k+2m)$ and $J_1^2=K(m+\tfrac12)$, we obtain
\begin{equation}\label{eq:firstmoment}
2m\sum_{k=0}^K\rho_k k+
\sum_{k=0}^K\rho_k k^2
=K(m+\tfrac12).
\end{equation}
To obtain the first moment $\sum_k\rho_kk$ to order $1/m$ from Eq.~\eqref{eq:firstmoment}, we need the second moment $\sum_k\rho_kk^2$ to leading order. It follows from the second moment of the spectral measure of $M_e$ at site $0$. Since the only nonzero entries of the first row of $M_e$ are $J_1^2$ and $J_1J_2$, with $J_2^2=m+K-\tfrac12$,
\[
\sum_{k=0}^K\rho_ky_k^2
=\bra0M_e^2\ket0=J_1^2\big(J_1^2+J_2^2\big).
\]
Dividing by $4m^2$ and using $k\leq K$, we find that, at fixed $K$, $\sum_k\rho_kk^2=K(K+1)/4+O(m^{-1})$. Equation~\eqref{eq:firstmoment} then gives
\begin{equation}
\sum_{k=0}^K\rho_k k
=\frac K2-\frac{K(K-1)}{8m}+O(m^{-2}).
\end{equation}

From Eq.~\eqref{eq:wrho}, the total spectral weight of the upper band is
\begin{equation}
W_+=\sum_{k=1}^K\rho_k\frac{k}{2(m+k)}.
\end{equation}
Expanding the summand, $k/[2(m+k)]=k/(2m)-k^2/(2m^2)+O(m^{-3})$, and using the two moments yields
\begin{equation}\label{eq:Wplusasymp}
W_+=\frac{K}{4m}-\frac{K(3K+1)}{16m^2}+O(m^{-3}).
\end{equation}
Together with Eq.~\eqref{eq:Podd}, this gives the uniform bound $P_{\rm det}(t)\leq K/m+O(m^{-2})$. An exact bound follows directly from Eq.~\eqref{eq:Poddrho}: since $(m+k)^2\geq m^2$ for $m>0$, the first-moment relation~\eqref{eq:moment} gives
\begin{equation}
P_{\rm det}(t)\leq\frac{1}{m^2}\sum_{k=0}^K\rho_ky_k=\frac{J_1^2}{m^2}=\frac Km+\frac{K}{2m^2}
\end{equation}
at all times.

Similarly, expanding the summand in Eq.~\eqref{eq:Pavgrho} gives
\[
\frac{k(k+2m)}{2(m+k)^2}
=\frac{k}{m}-\frac{3k^2}{2m^2}+O(m^{-3}),
\]
and hence, with the same two moments,
\begin{equation}\label{eq:Pavgasymp}
\overline P_{\rm det}
=\frac{K}{2m}-\frac{K(2K+1)}{4m^2}+O(m^{-3})
=\frac{N}{4m}+O(m^{-2}).
\end{equation}
These estimates quantify the population suppression observed in Ref.~\cite{Hefei}. For large detuning, the eigenstates of the lower band have only a small population on the detuned sites, whereas those of the upper band, which are predominantly supported on these sites, carry only a small fraction of the initial state. Both effects contribute to keeping the detuned sites weakly populated throughout the evolution.

The vanishing weight of the upper band also has a consequence for state transfer. Substituting Eq.~\eqref{eq:Wplusasymp} into Eq.~\eqref{eq:fpi} gives
\begin{equation}\label{eq:fidelityasymp}
|f_{0N}(\pi)|^2
=1-\Big[\frac Km-\frac{K(4K+1)}{4m^2}+O(m^{-3})\Big]\sin^2(\pi m).
\end{equation}
Thus, although perfect state transfer at $t=\pi$ requires integer $m$, the transfer probability approaches unity in the large-detuning limit even for non-integer values of $m$. This reduced sensitivity to the arithmetic condition on $m$ concerns variations of the detuning parameter within the exactly solvable family, rather than independent perturbations of the local fields.

\subsubsection{Effective Krawtchouk dynamics}\label{sec:krawtchouk}

The decomposition into two-level systems provides a natural way to derive the effective dynamics on the even sublattice in the large-detuning limit. Recall that the eigenvectors $u_k$ of $M_e$ satisfy
\[
M_eu_k=y_ku_k,\qquad y_k=k(k+2m),
\]
and that the corresponding eigenvalues in the lower band of $J$ are
\[
\lambda_k^-=m-\sqrt{m^2+y_k}=-k.
\]
For $m>0$, identifying each eigenstate of the lower band with its corresponding mode $u_k$ on the even sublattice, we obtain the Hamiltonian
\begin{equation}\label{eq:Hlow}
H_{\rm low}=m\id-\sqrt{m^2\id+M_e}.
\end{equation}
This operator is exactly equivalent to the restriction of $J$ to its lower spectral band.

To see how it describes the dynamics on the even sites, let $\Pi_e=(\id+Z)/2$ denote the projector onto the even sublattice. The decomposition into two-level systems gives
\begin{equation}
\begin{aligned}
\Pi_e\e^{-\ii tJ}\Pi_e\,u_k
={}&\left(a_k\e^{\ii kt}
+b_k\e^{-\ii(2m+k)t}\right)u_k,
\end{aligned}
\end{equation}
where $a_k$ and $b_k$ are the coefficients introduced above, with $a_0=1$ and $b_0=0$. On the other hand,
\[
\e^{-\ii tH_{\rm low}}u_k=\e^{\ii kt}u_k.
\]
Since $a_k+b_k=1$ and $b_k=k/[2(m+k)]$, the difference between these two evolutions is bounded, in operator norm on the even sublattice, by
\begin{equation}
\left\|\Pi_e\e^{-\ii tJ}\Pi_e
-\e^{-\ii tH_{\rm low}}\right\|
\leq\frac{K}{m+K}.
\end{equation}
The dynamics generated by $H_{\rm low}$ thus approximates the projected evolution uniformly in time as $m$ increases.

At fixed $K$, the norm of $M_e$ grows linearly with $m$. Expanding the square root in Eq.~\eqref{eq:Hlow} gives
\begin{equation}\label{eq:Hlowexp}
H_{\rm low}=-\frac{M_e}{2m}
+\frac{M_e^2}{8m^3}+O(m^{-2}).
\end{equation}
The leading term,
\begin{equation}\label{eq:heffzz}
H_{\rm eff}=-\frac{M_e}{2m}
=-\frac{A_{eo}A_{oe}}{2m},
\end{equation}
is precisely the effective Hamiltonian obtained by second-order perturbation theory in Ref.~\cite{Hefei} (their Eqs.~(10)--(11)). Equation~\eqref{eq:Hlow} provides its exact spectral counterpart, while Eq.~\eqref{eq:Hlowexp} gives the corrections to the perturbative approximation.

Using the entries of $M_e$ given in Appendix~\ref{app:dualhahn}, we find that the couplings and fields of $H_{\rm eff}$ satisfy, as $m\to\infty$,
\begin{equation}\label{eq:heffzzlim}
\begin{aligned}
-\frac{J_{2k+1}J_{2k+2}}{2m}
&\to-\tfrac12\sqrt{(k+1)(K-k)},\\
-\frac{J_{2k}^2+J_{2k+1}^2}{2m}
&\to-\frac K2.
\end{aligned}
\end{equation}
The alternating gauge transformation $\ket{2k}\mapsto(-1)^k\ket{2k}$ makes the couplings positive, and the uniform field contributes only an overall phase. The limiting Hamiltonian is therefore that of the symmetric Krawtchouk chain with $K+1$ sites.

At the level of orthogonal polynomials, this reduction corresponds to the limit of the dual Hahn polynomials $R_k(y(x);m-\tfrac12,m-\tfrac12,K)$, with $y(x)=x(x+2m)$, to the symmetric Krawtchouk polynomials on the linear grid $x=0,\dots,K$~\cite[Sec.~9.6]{KLS}.

The reduction to the Krawtchouk chain is also uniform in time. Indeed, $H_{\rm low}$ and the limiting Hamiltonian defined by Eqs.~\eqref{eq:heffzzlim} have the same spectrum $\{-K,\dots,0\}$, with unit gaps, and differ by $O(m^{-1})$. Their spectral projectors therefore differ by $O(m^{-1})$, and so do the evolutions they generate, at all times. The second-order Hamiltonian $H_{\rm eff}$ does not have this property: its eigenvalues $-y_k/(2m)=-k-k^2/(2m)$ are not equally spaced, and its evolution remains close to the exact one only for times short compared with $2m/K^2$. For the five-qubit chain with $m=4$, it gives a transfer probability of $0.72$ at $t=\pi$, whereas the exact chain transfers the excitation perfectly at this time.

The populations of the even sites consequently approach those of a Krawtchouk chain (Sec.~\ref{sec:twoways}). The excitation propagates along the even sublattice, with the detuned odd sites mediating the effective couplings through virtual transitions. This explains how the zig-zag chain retains the transfer properties of a Krawtchouk chain while suppressing the population of every other site.

\subsection{Fractional revival and mirror symmetry}\label{sec:alt}

We now examine the constraints that alternating fields impose on fractional revival. We first characterize spectrally the mirror-symmetric chains with alternating fields. We then show that the decomposition into even and odd sublattices, together with the decomposition into symmetric and antisymmetric reflection sectors, leads to a no-go theorem for fractional revival between the ends. This result explains the symmetry-breaking deformation used in Ref.~\cite{Hefei}.

\subsubsection{Spectral characterization of alternating fields}

Consider a chain with alternating fields
\begin{equation}\label{eq:altfields}
B_\ell=c+(-1)^\ell d,
\end{equation}
where $c$ is the mean value of the two fields and $2d$ is their difference. The zig-zag chain corresponds to $c=m$ and $d=-m$.

For these fields to be compatible with mirror symmetry, the chain must have an odd number of sites, unless $d=0$. Indeed, for $N$ odd, the condition $B_\ell=B_{N-\ell}$ forces $d=0$. We shall therefore take $N=2K$.

\medskip
\noindent\textit{Spectral characterization.} A mirror-symmetric Jacobi matrix with positive couplings has the alternating fields~\eqref{eq:altfields} if and only if its spectrum is of the form
\begin{equation}\label{eq:altspec}
\{c\pm\kappa_j\}_{j=1}^K\cup\{c+d\},
\end{equation}
where $|d|<\kappa_1<\dots<\kappa_K$.

\medskip
\noindent
To establish the direct implication, we use the sublattice decomposition of Sec.~\ref{sec:sublattice}. Writing
\[
J=c\id+dZ+A,
\]
where $A$ contains the couplings and has vanishing diagonal entries, we have
\[
(J-c\id)^2=A^2+d^2\id.
\]
For every positive eigenvalue $y$ of the sublattice matrices $M_e$ and $M_o$, defined as in Sec. \ref{sec:sublattice} for the present couplings, the corresponding modes $u$ and $v$ span a two-dimensional invariant subspace of $J$. The restriction of $J$ to this subspace is
\begin{equation}\label{eq:2x2}
\begin{pmatrix}
c+d&\sqrt y\\
\sqrt y&c-d
\end{pmatrix},
\end{equation}
with eigenvalues
\[
\lambda_\pm=c\pm\sqrt{d^2+y}.
\]
The additional zero mode of $M_e$, supported entirely on the even sublattice, is an eigenvector of $J$ with eigenvalue $c+d$.

Since the positive eigenvalues $y_1<\dots<y_K$ of $M_e$ are simple, we obtain the spectrum~\eqref{eq:altspec} with
\[
\kappa_j=\sqrt{d^2+y_j}.
\]
In particular, the unpaired eigenvalue $c+d$ lies between $c-\kappa_1$ and $c+\kappa_1$. The ordered eigenvalues are therefore
\begin{equation}\label{eq:order}
\begin{aligned}
\lambda_{K\mp j}&=c\mp\kappa_j,
\qquad j=1,\dots,K,\\
\lambda_K&=c+d.
\end{aligned}
\end{equation}
Note that the direct implication does not require mirror symmetry.

The converse follows from the uniqueness of the reconstruction of a mirror-symmetric Jacobi matrix from its spectrum, recalled in Sec.~\ref{sec:setup}.

Consider the unique mirror-symmetric Jacobi matrix $A$ with positive couplings and spectrum
\[
\{0\}\cup
\left\{\pm\sqrt{\kappa_j^2-d^2}\right\}_{j=1}^K.
\]
We first show that its diagonal entries vanish. The transformation $A\mapsto-ZAZ$ leaves the couplings unchanged and reverses the signs of the diagonal entries. Moreover, $-ZAZ$ has the opposite eigenvalues of $A$ and hence, by construction, the same spectrum. It also preserves mirror symmetry, since $Z$ commutes with $\Rf$ for even $N$. By uniqueness,
\[
-ZAZ=A,
\]
which implies that all diagonal entries of $A$ vanish.

The matrix $c\id+dZ+A$ is thus mirror-symmetric and has the alternating fields~\eqref{eq:altfields}. By the direct implication, its spectrum is precisely~\eqref{eq:altspec}. Uniqueness then establishes the converse.

\subsubsection{A no-go theorem for fractional revival}

A useful way of understanding fractional revival in a mirror-symmetric chain is to decompose the one-excitation space into the symmetric and antisymmetric eigenspaces of the reflection operator $\Rf$.

For $N=2K$, introduce the states
\begin{equation}
\ket{\ell,\pm}
=\frac{\ket\ell\pm\ket{N-\ell}}{\sqrt2},
\qquad \ell=0,\dots,K-1.
\end{equation}
The symmetric sector contains in addition the central state $\ket K$. In this basis, the Hamiltonian decomposes as
\begin{equation}\label{eq:reflectionblocks}
J\simeq J_+\oplus J_-,
\end{equation}
where $J_+$ and $J_-$ are Jacobi matrices of dimensions $K+1$ and $K$, respectively.

The matrix $J_-$ describes the first $K$ sites of the original chain, with fields $B_0,\dots,B_{K-1}$ and couplings $J_1,\dots,J_{K-1}$. The matrix $J_+$ describes the first $K+1$ sites, with the last coupling replaced by $\sqrt2J_K$. In particular, both reduced chains inherit the alternating fields of the original chain.

The states at the two ends can be written as
\begin{equation}
\begin{aligned}
\ket0&=\frac{\ket{0,+}+\ket{0,-}}{\sqrt2},\\
\ket N&=\frac{\ket{0,+}-\ket{0,-}}{\sqrt2}.
\end{aligned}
\end{equation}
Since the two reflection sectors evolve independently, the fractional revival condition~\eqref{eq:frdef} is equivalent to
\begin{equation}\label{eq:sectorreturns}
\e^{-\ii TJ_\pm}\ket{0,\pm}
=\e^{\ii\phi_\pm}\ket{0,\pm},
\end{equation}
where the phases $\e^{\ii\phi_\pm}$ are related to the revival amplitudes of Eq.~\eqref{eq:frdef} by $
\e^{\ii\phi_\pm}=\zeta_0\pm\zeta_N.$

Fractional revival between the ends of a mirror-symmetric chain is thus equivalent to simultaneous perfect returns in the two reduced chains. The return phases determine the revival amplitudes through
\begin{equation}\label{eq:zetaphases}
\begin{aligned}
\zeta_0&=\tfrac12\big(\e^{\ii\phi_+}
+\e^{\ii\phi_-}\big),\\
\zeta_N&=\tfrac12\big(\e^{\ii\phi_+}
-\e^{\ii\phi_-}\big).
\end{aligned}
\end{equation}
In particular,
\[
|\zeta_N|^2=
\sin^2\left(\frac{\phi_+-\phi_-}{2}\right).
\]
A nontrivial fractional revival therefore requires a relative phase different from $0$ and $\pi$ modulo $2\pi$.

We now show that alternating fields preclude such a relative phase.

\medskip
\noindent\textit{Lemma.} Consider a chain with at least two sites, positive couplings and alternating fields $c+d$ and $c-d$. If it exhibits a perfect return at an end at time $T$, its return phase must be $\pm\e^{-\ii Tc}$.

\medskip
\noindent
Indeed, independently of the number of sites, the sublattice decomposition implies that the nonzero eigenvalues of the sublattice matrices give rise to pairs of eigenvalues $c\pm\kappa_j$. Since every eigenvector of a Jacobi matrix with positive couplings has a nonzero component at either end, a perfect return at an end requires all the eigenvalues to acquire the same dynamical phase $\e^{\ii\phi}$. In particular, for any such pair,
\begin{equation}\label{eq:pairs}
\e^{-\ii T(c-\kappa_j)}
=\e^{-\ii T(c+\kappa_j)}
=\e^{\ii\phi}.
\end{equation}
Multiplying the two equalities gives
\[
\e^{2\ii\phi}=\e^{-2\ii Tc},
\]
and hence $\e^{\ii\phi}=\pm\e^{-\ii Tc}$.

\medskip
\noindent\textit{No-go theorem.} A mirror-symmetric chain with alternating or constant fields and an odd number of sites greater than three cannot exhibit nontrivial fractional revival between its ends.

\medskip
\noindent
For $K\geq2$, both reduced chains $J_+$ and $J_-$ contain at least two sites. Since they inherit the alternating fields of the original chain, the lemma applies to both of them. If they exhibit simultaneous perfect returns at time $T$, both return phases $\e^{\ii\phi_\pm}$ are equal to $\e^{-\ii Tc}$ up to a sign. The relative phase is therefore either $0$ or $\pi$. From Eq.~\eqref{eq:zetaphases}, we immediately obtain
\begin{equation}\label{eq:nogo}
\zeta_0\zeta_N=0.
\end{equation}
The only possible revivals at the two ends are consequently a complete return or perfect state transfer.

The obstruction to nontrivial fractional revival thus originates in the coexistence of the bipartite structure with alternating fields and mirror symmetry.

Related obstructions are known for uniform chains. From four sites on, no choice of fields produces PST between the ends~\cite{KLYpot}. Without fields, PST or nontrivial fractional revival occurs only on chains of two, three or four sites~\cite{CCTVZ}. The no-go theorem allows arbitrary mirror-symmetric couplings, but restricts the fields to alternating or constant values.

\subsubsection{The three-site exception}

For three sites ($K=1$), the two reduced chains are
\begin{equation}
J_+=
\begin{pmatrix}
c+d&\sqrt2J_1\\
\sqrt2J_1&c-d
\end{pmatrix},
\qquad
J_-=(c+d).
\end{equation}
While the return phase of $J_+$ is constrained by the lemma, the one-site chain $J_-$ exhibits a perfect return at every time $T$, with phase $\e^{-\ii T(c+d)}$. The relative phase between the two sectors is therefore no longer restricted to $0$ or $\pi$.

Consider in particular the three-qubit zig-zag chain, with spectrum $\{-1,0,2m+1\}$. The eigenvalues $-1$ and $2m+1$ belong to the symmetric sector, while the eigenvalue $0$ belongs to the antisymmetric sector.

The symmetric sector exhibits a perfect return whenever
\[
\e^{\ii T}=\e^{-\ii T(2m+1)},
\]
that is, at the times
\begin{equation}\label{eq:T3}
T=\frac{j\pi}{m+1},
\qquad j=1,2,\dots.
\end{equation}
The return phases of the two sectors are then $\e^{\ii\phi_+}=\e^{\ii T}$ and $\e^{\ii\phi_-}=1$. The revival amplitudes are accordingly
\begin{equation}\label{eq:zeta3}
\begin{aligned}
\zeta_0&=\tfrac12\big(\e^{\ii T}+1\big),\\
\zeta_N&=\tfrac12\big(\e^{\ii T}-1\big).
\end{aligned}
\end{equation}
Up to an overall phase, the state at a revival time is therefore
\[
\cos(T/2)\ket0+\ii\sin(T/2)\ket2.
\]

For odd integer $m$, the time $T=\pi/2$ satisfies Eq.~\eqref{eq:T3} and yields a balanced fractional revival, halfway through the perfect transfer time. No deformation of the chain is required to generate the Bell state. This property will be exploited in Sec.~\ref{sec:2d}.

\subsubsection{Isospectral deformation and symmetry breaking}

For five sites or more, the no-go theorem implies that the zig-zag chain cannot exhibit nontrivial fractional revival as long as both its alternating fields and mirror symmetry are preserved. To retain the alternating fields responsible for population suppression, mirror symmetry must therefore be broken.

This is precisely what is achieved by the isospectral deformation introduced in Ref.~\cite{GVZ} and used experimentally in Ref.~\cite{Hefei}.

Suppose that the original mirror-symmetric chain exhibits PST at time $T$. Its evolution operator at that time is
\begin{equation}
\e^{-\ii TJ}=\e^{\ii\phi}\Rf.
\end{equation}
Consider the orthogonal involution $V$ of Ref.~\cite{GVZ}, whose action on each pair of reflected sites $(\ket\ell,\ket{N-\ell})$ is represented by
\begin{equation}
V_\theta=
\begin{pmatrix}
\sin\theta&\cos\theta\\
\cos\theta&-\sin\theta
\end{pmatrix},
\end{equation}
and which leaves the central site invariant. The deformed Hamiltonian
\begin{equation}
\widetilde J=VJV^{\mathsf T}
\end{equation}
has the same spectrum as $J$. Its evolution at the original transfer time is
\[
\e^{-\ii T\widetilde J}
=\e^{\ii\phi}V\Rf V^{\mathsf T}.
\]
In each pair of reflected sites, the transformed reflection is represented by
\begin{equation}
V_\theta
\begin{pmatrix}0&1\\1&0\end{pmatrix}
V_\theta^{\mathsf T}
=
\begin{pmatrix}
\sin2\theta&\cos2\theta\\
\cos2\theta&-\sin2\theta
\end{pmatrix}.
\end{equation}
In particular,
\begin{equation}
\e^{-\ii T\widetilde J}\ket0
=\e^{\ii\phi}
\big(\sin2\theta\ket0+\cos2\theta\ket N\big).
\end{equation}
The deformation thus converts PST into fractional revival, with a balanced revival obtained for $\theta=\pi/8$.

The deformation preserves the tridiagonal structure of the Hamiltonian. For an odd number of sites, its only effect on the couplings is to rescale the two central ones:
\begin{equation}
\begin{aligned}
\widetilde J_K
&=J_K(\cos\theta+\sin\theta),\\
\widetilde J_{K+1}
&=J_{K+1}(\cos\theta-\sin\theta).
\end{aligned}
\end{equation}
These are precisely the modifications implemented in Ref.~\cite{Hefei}.

Since reflected sites belong to the same sublattice for even $N$, $V$ commutes with $Z$. The alternating fields are consequently unchanged under the deformation. The population law~\eqref{eq:supp} therefore remains valid for the eigenstates of $\widetilde J$.

The preservation of the alternating fields and of the spectrum also ensures that the dynamical suppression of the detuned sites survives the deformation. Indeed, the two-level decomposition still applies, and Eq.~\eqref{eq:Poddrho} holds with the spectral weights $\widetilde\rho_k$ of the deformed even block. For $m>0$,
\begin{equation}
\begin{aligned}
\widetilde P_{\rm det}(t)
&=\sum_{k=1}^K\widetilde\rho_k
\frac{k(k+2m)}{(m+k)^2}
\sin^2((m+k)t)\\
&\leq\frac{1}{m^2}
\sum_{k=1}^K\widetilde\rho_k k(k+2m).
\end{aligned}
\end{equation}
The sum in the last expression is the first spectral moment of the deformed even block at site $0$. For $K\geq2$, the first coupling is unaffected by the deformation, so that this moment is still $J_1^2=K(m+\tfrac12)$. We thus obtain the uniform bound
\begin{equation}
\widetilde P_{\rm det}(t)
\leq\frac Km+\frac{K}{2m^2}.
\end{equation}
The suppression of the detuned-site population is consequently preserved in the large-detuning limit.

The five-qubit chain of Ref.~\cite{Hefei} illustrates how the isospectral deformation overcomes the no-go theorem without sacrificing the mechanism of population suppression. In contrast, as shown above, the three-qubit chains used to construct the $3\times3$ network need not be deformed.

We conclude with two observations on the scope of the no-go theorem. First, it includes the case of constant fields ($d=0$). The chain is then bipartite up to a shift of the energy, and the revival amplitudes between its ends are real up to a common phase, as for two vertices in the same class of a bipartite graph~\cite{CCTVZ}. Mirror symmetry and unitarity then require $\mathrm{Re}(\bar\zeta_0\zeta_N)=0$, so that one of the two amplitudes must vanish. The mirror-symmetric para-Krawtchouk chains that exhibit nontrivial fractional revival on an odd number of sites greater than three can therefore have neither constant nor alternating fields. We shall return to this observation in Sec.~\ref{sec:family}.

Second, the theorem concerns fractional revival exclusively at the two ends. It does not preclude revival on a larger set of sites. For example, the five-site chains with spectrum $\{-b,-a,d,a,b\}$, where $|d|<a<b$, studied in Ref.~\cite{FR3}, exhibit revival on sites $0$, $2$ and $4$. The spectral characterization established above shows that their fields are precisely $B_\ell=(-1)^\ell d$.

\subsection{Connection with the para-Krawtchouk chain}\label{sec:family}

The zig-zag and para-Krawtchouk chains~\cite{VZpK,GVZ} can be understood as two regimes of a single one-parameter spectral family. In view of the unified treatment of para families of orthogonal polynomials developed in Ref.~\cite{Para}, this connection is also of interest from the standpoint of special functions. Here, we focus on how the relative displacement of the two spectral lattices determines the local fields and the possibility of perfect state transfer and fractional revival.

Let $N=2K$ and consider the bi-lattice of Ref.~\cite[Eq.~(6.8)]{GVZ},
\begin{equation}\label{eq:S}
S(\dd)=\{0,2,\dots,N\}\cup\{\dd,\dd+2,\dots,\dd+N-2\},
\end{equation}
formed of two lattices of spacing $2$ shifted by $\dd$. We take $\dd$ real and distinct from the even integers of the interval $[-N+2,N]$, for which two points would coincide, and we denote by $C(\dd)$ the unique mirror-symmetric chain with positive couplings and spectrum $S(\dd)$.

The family is symmetric about $\dd=1$. Indeed, $S(2-\dd)=N-S(\dd)$, and $N\id-ZC(\dd)Z$ is a mirror-symmetric Jacobi matrix with positive couplings and spectrum  $N-S(\dd)$, so that, by uniqueness,
\begin{equation}\label{eq:sym}
C(2-\dd)=N\id-ZC(\dd)Z.
\end{equation}
It is therefore sufficient to consider $\dd\ge1$.

For $0<\dd<2$, the two lattices are interlaced and $C(\dd)$ is the para-Krawtchouk chain, with the couplings and fields given by Eq.~(6.10) of Ref.~\cite{GVZ}. At $T=\pi$, the phases $\e^{-\ii\pi\lambda}$ are equal to $1$ on the first lattice and to $\e^{-\ii\pi\dd}$ on the second. By Eq.~\eqref{eq:fr}, the chain has a two-site revival at this time~\cite{GVZ}, with
\begin{equation}\label{eq:fpara}
|f_{0N}(\pi)|=\sin\frac{\pi\dd}2.
\end{equation}

For $\dd>N$, the two lattices are separated by a gap, and $C(\dd)$ is the zig-zag chain up to an affine change of the energy:
\begin{equation}\label{eq:regime}
C(\dd)=2J^{\rm zz}+N\id,\qquad2m+1=\frac{\dd-N}2,
\end{equation}
where $J^{\rm zz}$ denotes the Jacobi matrix of the zig-zag chain~\eqref{eq:zz} with the detuning parameter $m$. Indeed, the map $\lambda\mapsto2\lambda+N$ sends the spectrum~\eqref{eq:spec} onto
\begin{equation}\label{eq:Simage}
\{0,2,\dots,2K\}\cup\{2K+4m+2,\dots,4K+4m\},
\end{equation}
which is $S(N+4m+2)$, and two mirror-symmetric chains with the same spectrum coincide.

Neither closed form extends to the other regime. Continued to $\dd>N$, the formulas (6.10) of Ref.~\cite{GVZ}, in which 
\begin{equation}
J_\ell^2\propto(2\ell-N-1)^2-(\dd-1)^2,
\end{equation} give $J_\ell^2<0$ for every $\ell$, since 
\begin{equation}
|2\ell-N-1|\le N-1<\dd-1.    
\end{equation}
Continued to $\dd<N$, the dual $-1$ Hahn coefficients~\eqref{eq:VZ46} give $u_1=4(1+2\xi)N<0$, since
\begin{equation}
    \xi=m=(\dd-N-2)/4<-\tfrac12.
\end{equation}

The family passes twice through the Krawtchouk chain. Indeed, $S(1)=\{0,1,\dots,N\}$ and $S(N+2)=\{0,2,\dots,2N\}$, so that $C(1)$ and $C(N+2)$ are Krawtchouk chains, with the spacings $1$ and $2$.

The para-Krawtchouk parameter and the zig-zag detuning are thus one and the same parameter $\dd$, in two regimes. When the lattices are interlaced, $\dd$ sets the amplitudes of the revival. When they are separated, it sets the detuning $m$ and the suppression of the detuned sites.

\begin{figure*}[t]
\centering\includegraphics[width=\textwidth]{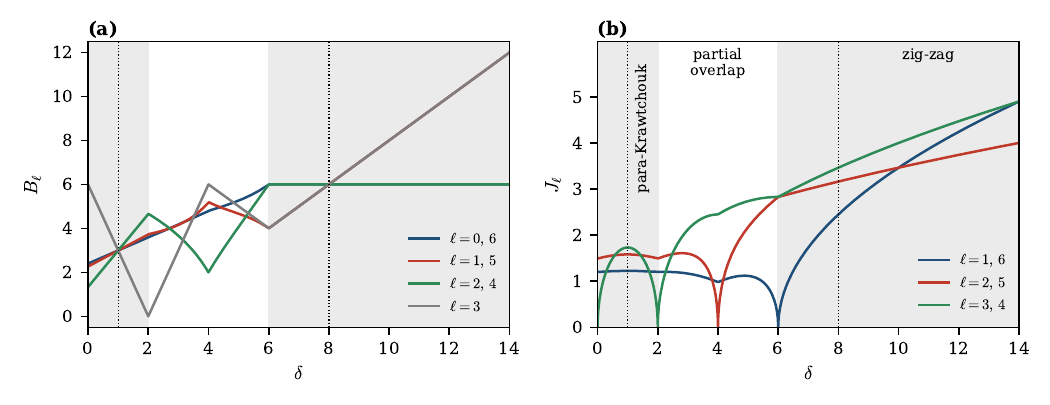}
\caption{The family $C(\dd)$ for $N=6$: (a) fields and (b) couplings as functions of $\dd$. The shaded regions are the para-Krawtchouk regime $0<\dd<2$ and the zig-zag regime $\dd>6$; the dotted lines mark the two Krawtchouk chains, $\dd=1$ and $\dd=8$. At the excluded points $\dd=0,2,4,6$ two eigenvalues coincide and a pair of couplings vanishes, so that the chain splits. In the zig-zag regime the fields of the even sites are constant and those of the odd sites grow linearly with $\dd$.}
\label{fig:family}
\end{figure*}

In the intermediate regime $2<\dd<N$, the two lattices overlap partially. The chain $C(\dd)$ still exists, but its spectrum is not of the form~\eqref{eq:altspec}, in which the $j$th smallest and the $j$th largest eigenvalues are symmetric about $c$ for every $j$. Here the smallest point $0$ and the largest point $\dd+N-2$ give $c=(\dd+N-2)/2$, whereas the $\lceil\dd/2\rceil$th smallest point, $2\lceil\dd/2\rceil-2$, and the $\lceil\dd/2\rceil$th largest point, $N$, give $c=\lceil\dd/2\rceil-1+N/2$. The two values coincide only when $\dd$ is an even integer, which is excluded. The fields of $C(\dd)$ are therefore neither constant nor alternating. We do not know simple explicit expressions for its fields and couplings, which the Euclidean algorithm of Sec.~\ref{sec:setup} gives from the spectrum; they are shown in Fig.~\ref{fig:family} for $N=6$.

The intermediate regime also allows neither exact perfect state transfer nor exact nontrivial fractional revival between the ends, although approximate revivals are not excluded. Indeed, writing $2a<\dd<2a+2$, with $1\leq a\leq K-1$, we observe that the first two eigenvalues, $0$ and $2$, have opposite reflection parities. On the other hand, the eigenvalues $2a$ and $2a+2$ are separated by exactly one spectral point, namely $\dd$, and therefore have the same reflection parity.

A revival between the ends requires the latter two eigenvalues to acquire the same dynamical phase, which implies $\e^{-2\ii T}=1$. The eigenvalues $0$ and $2$ then also acquire the same phase. The return phases of the two reflection sectors must consequently coincide, implying $\zeta_N=0$. Thus, only a complete return is possible. This obstruction follows from the spectrum alone, without explicit knowledge of the couplings and fields.

The situation is different for an even number of qubits. For $N$ odd, the bi-lattice is
\begin{equation}\label{eq:Sodd}
S'(\dd)=\{0,2,\dots,N-1\}\cup\{\dd,\dd+2,\dots,\dd+N-1\},
\end{equation}
with $(N+1)/2$ points in each lattice. It is symmetric about $(N-1+\dd)/2$ for every $\dd$, so that, by the uniqueness argument used above, the mirror-symmetric chain with the spectrum $S'(\dd)$ has constant fields in every regime. In the interlaced regime, it is the para-Krawtchouk chain of Eq.~(6.9) of Ref.~\cite{GVZ}. For $\dd>N-1$, it is the dual $-1$ Hahn chain with $N$ odd of Ref.~\cite{VZdm1H}, which, as noted there, is the chain of Shi, Li, Song and Sun~\cite{Shi} studied by Stoilova and Van der Jeugt~\cite{SVdJ}.

Among mirror-symmetric chains, the zig-zag structure is thus specific to an odd number of qubits. With an even number, alternating fields require breaking the mirror symmetry. An example is the dual $-1$ Hahn chain with unequal parameters, $\xi=\eta+1$ with $\eta$ an integer: it has alternating fields and a spectrum on two lattices separated by a gap, and it transfers the state perfectly from the first site to the next-to-last one~\cite{CVZZ19}.

\section{The dome chain}\label{sec:dome}

We now turn to the dome chain, in which all intermediate sites are detuned from the ends. Its identification with the dual Hahn chain provides an exact description of the dynamics and, in particular, of the two eigenstates that dominate the transfer in the large-detuning limit.

\subsection{Identification with the dual Hahn chain}\label{sec:domeid}

The dome chain of Ref.~\cite{Hefei2} consists of $N_W$ qubits, labeled $n=1,\dots,N_W$, and depends on a positive detuning parameter $m$. The prescribed spectrum, frequencies and couplings are given by their Eqs.~(44)--(46), which, in units where $\Jc=1$, read
\begin{equation}\label{eq:dome}
\begin{aligned}
&\lambda_s=s-\frac{N_W+1}2+\frac m2(s-1)(s-2),\\
&\omega_n=m(n-1)(N_W-n),\\
&J_n^2=\tfrac14\,n(N_W-n)
\big((n-1)m+1\big)\\
&\hspace{1cm}\times\big((N_W-n-1)m+1\big).
\end{aligned}
\end{equation}
Here $s,n=1,\dots,N_W$, and $J_n$ couples qubits $n$ and $n+1$ for $n=1,\dots,N_W-1$. The name dome refers to the parabolic profile of the local magnetic fields, which vanish at the ends and reach their maximum at the center [Fig.~\ref{fig:zz}(d)].

A chain with a quadratic spectrum was introduced by Albanese, Christandl, Datta and Ekert~\cite{ACDE} in their study of PST. For a chain with sites $\ell=0,\dots,N_A$, the spectrum is
\begin{equation}\label{eq:acdespec}
E_k=k(k+2\alpha+1),\qquad k=0,\dots,N_A,
\end{equation}
and the couplings and fields are
\begin{equation}\label{eq:acde}
\begin{aligned}
(J^A_\ell)^2&=(\ell+1)(N_A-\ell)
(\alpha+N_A-\ell)(\alpha+\ell+1),\\
h^A_\ell&=(\alpha+1)N_A+2\ell(N_A-\ell),
\end{aligned}
\end{equation}
where $J^A_\ell$ couples sites $\ell$ and $\ell+1$.

The identification of the two chains follows by setting
\begin{equation}\label{eq:map}
\ell=n-1,\qquad N_A=N_W-1,\qquad
\alpha=\frac1m-1.
\end{equation}
Substitution into Eq.~\eqref{eq:acde} gives
\begin{equation}\label{eq:domeacde}
J_n=\frac m2J^A_{n-1},\qquad
\omega_n=\frac m2h^A_{n-1}-\frac{N_A}{2}.
\end{equation}
The Jacobi matrix of the dome chain is therefore
\begin{equation}
J^{\rm dome}=\frac m2J^{\rm A}-\frac{N_A}{2}\id,
\end{equation}
where $J^{\rm A}$ denotes the Jacobi matrix of the chain of Ref.~\cite{ACDE}.

The same affine transformation maps the quadratic spectrum~\eqref{eq:acdespec} onto
\begin{equation}
\frac m2 E_k-\frac{N_A}{2}
=k-\frac{N_A}{2}+\frac m2 k(k-1),
\end{equation}
which is precisely the spectrum prescribed in Ref.~\cite{Hefei2}, with $k=s-1$.

The dome chain is thus the dual Hahn chain, up to an affine transformation of the energy. Its orthonormal polynomials in the spectral variable are the normalized dual Hahn polynomials $R_\ell(y(k);\alpha,\alpha,N_A)$, where
\[
y(k)=k(k+2\alpha+1).
\]
By duality, the spatial dependence of the eigenvectors is expressed in terms of the Hahn polynomials $Q_k(\ell;\alpha,\alpha,N_A)$, with the appropriate weight and normalization factors. This dual description will be particularly useful in analyzing the localization of the low-energy eigenstates at the ends of the chain.

For $m=0$, the frequencies and couplings in Eq.~\eqref{eq:dome} reduce to those of the Krawtchouk chain. This corresponds to the limit $\alpha\to\infty$ of the dual Hahn chain.

\subsection{Perfect state transfer and fractional revival}\label{sec:domepst}

The quadratic spectrum of the dome chain allows for a simple characterization of perfect state transfer and fractional revival. The spacings between consecutive eigenvalues are
\begin{equation}\label{eq:domespacing}
\lambda_{s+1}-\lambda_s=1+m(s-1).
\end{equation}
For a chain with at least three sites, the first two spacings, $1$ and $1+m$, must both be odd multiples of $\pi/\tau$ for PST to occur at time $\tau$. This requires
\[
\tau=M\pi,\qquad m\tau=2q\pi,
\]
where $M$ is odd and $q$ is an integer. These conditions are also sufficient, since
\[
\tau(\lambda_{s+1}-\lambda_s)
=\pi\big[M+2q(s-1)\big]
\]
is then an odd multiple of $\pi$ for every $s$.

The dome chain therefore exhibits PST if and only if
\begin{equation}\label{eq:domepst}
m=\frac{2q}{M},
\end{equation}
where $q$ and $M$ are positive coprime integers and $M$ is odd. The shortest transfer time is $\tau=M\pi$.

In terms of the dual Hahn parameter, this condition reads
\[
\alpha=\frac1m-1=\frac{M-2q}{2q},
\]
which is precisely the condition $\alpha=(2p+1)/(2q)$ obtained in Ref.~\cite{ACDE}. For integer $m$, PST occurs if and only if $m$ is even, with a transfer time $\tau=\pi$ (or $\pi/\Jc$ in physical units). This accounts for the parity rule observed in Ref.~\cite{Hefei2}.

We next examine fractional revival at half the perfect transfer time. Let $m=2q/M$ satisfy the PST condition and take $\tau=M\pi/2$. Labeling the eigenvalues by $k=s-1$, we obtain
\begin{equation}\label{eq:phase}
\e^{-\ii\tau\lambda_k}
=\e^{\ii M\pi N_A/4}
(-\ii)^{Mk}(-1)^{qk(k-1)/2}.
\end{equation}

For odd $q$, the phases, apart from the common factor $\e^{\ii M\pi N_A/4}$, reduce to
\[
\begin{cases}
1,& k\ \text{even},\\
(-\ii)^M,& k\ \text{odd}.
\end{cases}
\]
The symmetric and antisymmetric reflection sectors therefore exhibit simultaneous perfect returns, with a relative phase of $\pm\pi/2$, since $M$ is odd. Using the relation between the return phases and the revival amplitudes established in Sec.~\ref{sec:alt}, we obtain, up to an overall phase,
\begin{equation}\label{eq:zetadome}
\begin{aligned}
\zeta_0&=\tfrac12\big[1+(-\ii)^M\big],\\
\zeta_N&=\tfrac{(-1)^{N_A}}2
\big[1-(-\ii)^M\big].
\end{aligned}
\end{equation}
The revival is balanced, with $|\zeta_0|=|\zeta_N|=1/\sqrt2$.

For even $q$, the phases in Eq.~\eqref{eq:phase} are proportional to $(-\ii)^{Mk}$ and have period four in $k$. In particular, the eigenvalues with indices $0$ and $2$ acquire opposite phases although their eigenvectors have the same reflection parity. Fractional revival is therefore impossible at half the transfer time.

We thus find that, whenever the dome chain exhibits PST, it also exhibits balanced fractional revival at half the shortest transfer time if and only if $q$ in Eq.~\eqref{eq:domepst} is odd. For the integer values $m=2q$ considered in Ref.~\cite{Hefei2}, this reduces to the selection rule $m\equiv2\pmod4$ for balanced revival at the quarter period $\tau=\pi/2$.

\subsection{Spectral weights and transfer amplitudes}\label{sec:domeamp}

In the conventions of Sec.~\ref{sec:setup}, with $\ell=n-1$ and $N=N_W-1$, the fields and couplings of the dome chain are
\begin{equation}\label{eq:domechain}
\begin{gathered}
B_\ell=m\,\ell(N-\ell),\\
J_\ell^2=\tfrac14\,\ell(N+1-\ell)
\big[(\ell-1)m+1\big]\big[(N-\ell)m+1\big],
\end{gathered}
\end{equation}
and its eigenvalues are
\begin{equation}\label{eq:domespec}
\lambda_k=k-\frac N2+\frac m2\,k(k-1),
\qquad k=0,\dots,N.
\end{equation}

The duality between Hahn and dual Hahn polynomials provides two complementary descriptions of the eigenvectors. While the dual Hahn polynomials describe their dependence on the energy, the Hahn polynomials describe their dependence on the site index. The latter description is particularly useful for studying the spatial localization of the eigenstates.

Let $\varepsilon=1/m$, so that the Hahn parameter is $\alpha=\varepsilon-1$, and introduce the normalized Hahn weights~\cite[Sec.~9.5]{KLS}
\begin{equation}\label{eq:pi}
\pi_\ell=\binom N\ell
\frac{(\varepsilon)_\ell\,(\varepsilon)_{N-\ell}}
{(2\varepsilon)_N},
\qquad \ell=0,\dots,N.
\end{equation}
The Hahn polynomials $Q_k(\ell)=Q_k(\ell;\alpha,\alpha,N)$ satisfy the orthogonality relation
\begin{equation}
\sum_{\ell=0}^N\pi_\ell Q_k(\ell)Q_j(\ell)
=\|Q_k\|^2\delta_{kj}.
\end{equation}
By Hahn--dual Hahn duality,
\[
R_\ell(y(k);\alpha,\alpha,N)
=Q_k(\ell;\alpha,\alpha,N).
\]
In the convention of positive couplings adopted here, the normalized eigenvectors are accordingly given by
\begin{equation}\label{eq:domevecomp}
\langle\ell|\lambda_k\rangle
=(-1)^\ell\frac{\sqrt{\pi_\ell}}{\|Q_k\|}
Q_k(\ell).
\end{equation}
The alternating sign accounts for the conversion of the Hahn difference operator into a Jacobi matrix with positive off-diagonal entries. The probability of finding the excitation at site $\ell$ in the eigenstate $\ket{\lambda_k}$ is thus
\begin{equation}\label{eq:domevec}
|\langle\ell|\lambda_k\rangle|^2
=\frac{\pi_\ell Q_k(\ell)^2}{\|Q_k\|^2}.
\end{equation}

Since $Q_k(0)=1$, the spectral weights of the dome chain are
\[
w_k=|\langle0|\lambda_k\rangle|^2
=\frac{\pi_0}{\|Q_k\|^2}.
\]
They are the normalized dual Hahn weights~\cite[Sec.~9.6]{KLS}. Explicitly,
\[
w_0=\pi_0=\frac{(\varepsilon)_N}{(2\varepsilon)_N},
\]
and
\begin{equation}\label{eq:wdome}
w_k=\binom Nk
\frac{(2k-1+2\varepsilon)(\varepsilon)_N}
{(k-1+2\varepsilon)_{N+1}},
\end{equation}
for $k=1,\dots,N$. These expressions can also be derived directly from the spectrum using Eq.~\eqref{eq:w}, as shown in Appendix~\ref{app:wdome}.

The reflection parities of the eigenvectors give the transfer amplitude between the ends:
\begin{equation}\label{eq:f0Ndome}
f_{0N}(t)=\sum_{k=0}^N
(-1)^{N+k}w_k\,\e^{-\ii\lambda_kt}.
\end{equation}
The return amplitude $f_{00}(t)$ is obtained by omitting the factors $(-1)^{N+k}$.

More generally, substituting Eq.~\eqref{eq:domevecomp} into the spectral decomposition of the evolution operator yields the transfer amplitude between arbitrary sites:
\begin{equation}\label{eq:fdome}
\begin{split}
f_{\ell\ell'}(t)
={}&(-1)^{\ell+\ell'}
\frac{\sqrt{\pi_\ell\pi_{\ell'}}}{\pi_0}\\
&\times\sum_{k=0}^N
w_k Q_k(\ell)Q_k(\ell')
\,\e^{-\ii\lambda_kt}.
\end{split}
\end{equation}
The dynamics of the dome chain is thereby expressed entirely in terms of Hahn polynomials and their orthogonality data.

\subsection{Effective two-level dynamics}\label{sec:dometwo}

In the large-detuning limit, the zig-zag chain reduces to a Krawtchouk chain on the undetuned sites. The dome chain exhibits a different mechanism: its two ends exchange the excitation through a strongly coupled block of intermediate sites that remain weakly populated. The exact solution allows us to establish this reduction to a two-level system and to quantify its accuracy for arbitrary chain lengths.

\subsubsection{Separation of energy scales}

The fields~\eqref{eq:domechain} vanish at the ends, while all intermediate sites are detuned from them. However, increasing $m$ also increases the couplings. The two end couplings,
\begin{equation}\label{eq:J1}
J_1^2=J_N^2=\tfrac N4\big[(N-1)m+1\big],
\end{equation}
grow as $\sqrt m$, whereas the couplings between intermediate sites grow linearly with $m$. The internal couplings of the intermediate block are thus of the same order as its local fields. To establish that this block is out of resonance with the ends, one must examine its spectrum rather than the individual fields.

Let $J_I$ denote the principal submatrix of $J$ associated with the intermediate sites $1,\dots,N-1$. As $m\to\infty$, $J_I/m$ tends to the Jacobi matrix $D$ with diagonal entries
\[
D_{\ell\ell}=\ell(N-\ell),
\qquad \ell=1,\dots,N-1,
\]
and off-diagonal entries
\[
D_{\ell-1,\ell}
=\tfrac12\sqrt{\ell(\ell-1)(N+1-\ell)(N-\ell)},
\]
for $\ell=2,\dots,N-1$.

Since $J_1/m$ and $J_N/m$ vanish in this limit,
\begin{equation}
\lim_{m\to\infty}\frac{J}{m}
=0\oplus D\oplus0.
\end{equation}
On the other hand, the exact eigenvalues~\eqref{eq:domespec} satisfy
\[
\lim_{m\to\infty}\frac{\lambda_k}{m}
=\frac{k(k-1)}2.
\]
By continuity of the eigenvalues, it follows that
\begin{equation}\label{eq:Dspec}
\operatorname{Spec}(D)
=\left\{\frac{k(k-1)}2:\ k=2,\dots,N\right\}.
\end{equation}
In particular, the smallest eigenvalue of $D$ is $1$. All the energy levels of the intermediate block therefore become large and positive, with no low-energy mode that could resonate with the ends.

The spectrum of the full chain displays a corresponding separation between the low-energy doublet
\begin{equation}
\lambda_0=-\frac N2,\qquad
\lambda_1=1-\frac N2,
\end{equation}
and the remaining levels. The splitting of the doublet is exactly $1$, independently of $m$ and $N$, while the gap separating it from the higher levels is $1+m$.

This spectral separation and the localization of the low-energy eigenstates at the ends were observed in Ref.~\cite[Sec.~IV.A]{Hefei2}. The Hahn polynomials provide an exact description of this localization.

\subsubsection{Localization of the low-energy eigenstates}

The first two Hahn polynomials are
\[
Q_0(\ell)=1,\qquad Q_1(\ell)=1-\frac{2\ell}{N}.
\]
According to Eq.~\eqref{eq:domevec}, the site populations of the corresponding eigenstates are
\begin{equation}\label{eq:doublet}
\begin{aligned}
|\langle\ell|\lambda_0\rangle|^2
&=\pi_\ell,\\
|\langle\ell|\lambda_1\rangle|^2
&=\left(1-\frac{2\ell}{N}\right)^2
\frac{\pi_\ell}{\|Q_1\|^2},
\end{aligned}
\end{equation}
where
\[
\|Q_1\|^2=\frac{N+2\varepsilon}{N(1+2\varepsilon)},
\qquad \varepsilon=\frac1m,
\]
as shown in Appendix~\ref{app:wdome}.

The population profile of the lowest eigenstate is simply the Hahn weight $\pi_\ell$, while that of the second eigenstate is the same weight multiplied by a quadratic factor that vanishes at the central site when $N$ is even.

The spatial distribution of the lowest eigenstate can be understood from the ratio
\begin{equation}
\frac{\pi_{\ell+1}}{\pi_\ell}
=\frac{(N-\ell)(\ell+\varepsilon)}
{(\ell+1)(N-\ell-1+\varepsilon)}.
\end{equation}
The difference between the numerator and denominator is $(\varepsilon-1)(N-2\ell-1)$. The populations therefore increase from the ends towards the center for $m<1$, are uniform for $m=1$, and decrease towards the center for $m>1$. For $m>1$, both eigenstates of the doublet have their largest populations at the ends [Fig.~\ref{fig:dome}(a)].

To quantify their localization, consider the limit $\varepsilon\to0$. For any positive integer $r$,
\[
(\varepsilon)_r=\varepsilon(r-1)!
\big[1+O(\varepsilon)\big].
\]
Using this relation in Eq.~\eqref{eq:pi}, we obtain $\pi_0=\pi_N\to\tfrac12$, while
\begin{equation}\label{eq:pilarge}
\pi_\ell=\frac{N}{2m\,\ell(N-\ell)}
+O(m^{-2}),
\qquad 0<\ell<N.
\end{equation}
All asymptotic expansions in this section are taken at fixed $N$.

It follows from Eq.~\eqref{eq:domevecomp} that the two lowest eigenstates converge to
\begin{equation}\label{eq:endstates}
\begin{aligned}
\ket{e_0}&=\frac{\ket0+(-1)^N\ket N}{\sqrt2},\\
\ket{e_1}&=\frac{\ket0-(-1)^N\ket N}{\sqrt2},
\end{aligned}
\end{equation}
respectively. These are the symmetric and antisymmetric combinations of the end states, with their assignment to $\lambda_0$ and $\lambda_1$ determined by the reflection parity~\eqref{eq:parity}.

Let $I_0$ and $I_1$ denote the total populations of the intermediate sites in the two lowest eigenstates. From Eq.~\eqref{eq:doublet},
\[
I_0=1-2\pi_0,\qquad
I_1=1-\frac{2\pi_0}{\|Q_1\|^2}.
\]
Summing the asymptotic site populations and using
\[
\frac{N}{\ell(N-\ell)}
=\frac1\ell+\frac1{N-\ell},
\]
gives
\begin{equation}\label{eq:I01}
\begin{aligned}
I_0&=\frac{H_{N-1}}m+O(m^{-2}),\\
I_1&=\frac{H_{N-1}-2+2/N}m+O(m^{-2}),
\end{aligned}
\end{equation}
where $H_r=\sum_{j=1}^r1/j$ denotes the harmonic numbers. The details are given in Appendix~\ref{app:asym}.

By mirror symmetry, the spectral weights of the two lowest eigenstates satisfy $w_j=(1-I_j)/2$, $j=0,1$. Consequently,
\begin{equation}\label{eq:rest}
\begin{aligned}
1-w_0-w_1
&=\frac{I_0+I_1}{2}\\
&=\frac{H_{N-1}-1+1/N}{m}
+O(m^{-2}).
\end{aligned}
\end{equation}

Thus, not only do the two lowest eigenstates become localized at the ends, but they also account for nearly the entire spectral weight of an excitation initially localized at either end. These two properties underlie the effective two-level dynamics.

\subsubsection{Effective end-to-end dynamics}

Identifying the two lowest eigenstates with the corresponding end states~\eqref{eq:endstates} defines the Hamiltonian
\begin{equation}
H_{\rm ends}
=\lambda_0\ket{e_0}\bra{e_0}
+\lambda_1\ket{e_1}\bra{e_1}.
\end{equation}
In the basis $(\ket0,\ket N)$, this operator reads
\begin{equation}\label{eq:Hends}
H_{\rm ends}
=-\frac{N-1}{2}\id+\frac{(-1)^{N+1}}2\,\sigma_x,
\end{equation}
where $\sigma_x$ exchanges the two end states. The coupling strength is half the exact splitting of the low-energy doublet.

We can quantify the accuracy of this reduced description in much the same way as for the zig-zag chain in Sec.~\ref{sec:krawtchouk}. Let $\Pi_E=\ket0\bra0+\ket N\bra N$ denote the projector onto the end subspace. Since $\ket{e_0}$ and $\ket{e_1}$ have opposite reflection parities, the projected evolution $\Pi_E\e^{-\ii tJ}\Pi_E$ is diagonal in this basis, with diagonal entries
\[
g_j(t)=\bra{e_j}\e^{-\ii tJ}\ket{e_j},
\qquad j=0,1.
\]
The squared overlap of $\ket{e_j}$ with $\ket{\lambda_j}$ is $1-I_j$. Hence
\begin{equation}
g_j(t)=(1-I_j)\e^{-\ii t\lambda_j}+r_j(t),
\end{equation}
where $r_j(t)$ accounts for the contributions of the higher-energy eigenstates in the corresponding reflection sector.

Since their total spectral weight is $I_j$, we have $|r_j(t)|\leq I_j$, and therefore
\[
|g_j(t)-\e^{-\ii t\lambda_j}|\leq2I_j.
\]
This gives the operator-norm estimate on the end subspace
\begin{equation}\label{eq:domeuniform}
\left\|\Pi_E\e^{-\ii tJ}\Pi_E
-\e^{-\ii tH_{\rm ends}}\right\|
\leq2\max(I_0,I_1).
\end{equation}
By Eq.~\eqref{eq:I01}, the error is $O(m^{-1})$, uniformly in time.

This estimate also controls the population of the intermediate sites. For an excitation initially localized at site $0$, the decomposition $\ket0=(\ket{e_0}+\ket{e_1})/\sqrt2$ gives
\[
P_I(t)=1-\tfrac12\big(|g_0(t)|^2+|g_1(t)|^2\big).
\]
Using $|g_j(t)|\leq1$ and
\[
1-|g_j(t)|^2\leq4I_j,
\]
we obtain
\begin{equation}\label{eq:bound}
P_I(t)\leq2(I_0+I_1)=4(1-w_0-w_1).
\end{equation}
In the large-detuning limit, this yields
\begin{equation}
P_I(t)\leq
\frac{4(H_{N-1}-1+1/N)}{m}
+O(m^{-2}).
\end{equation}
The population of the intermediate sites is thus suppressed throughout the evolution, not merely at the transfer time.

For nine qubits, the maximum intermediate-site population over the interval $0\leq t\leq\pi$ decreases from approximately $0.67$ for $m=2$ to $0.26$ for $m=20$ and $0.06$ for $m=100$, compared with $0.99$ for the Krawtchouk chain.

\begin{figure*}[t]
\centering\includegraphics[width=\textwidth]{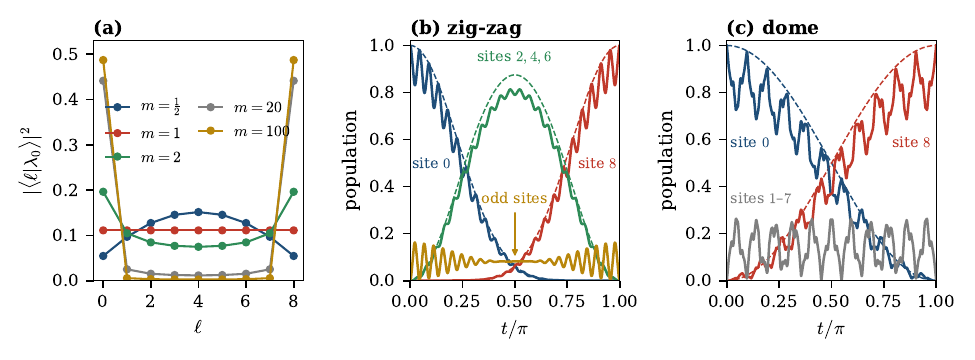}
\caption{(a) Population profiles of the lowest eigenstate of the dome chain with nine qubits, for $m=\tfrac12,1,2,20,100$: peaked at the center for $m<1$, uniform for $m=1$, and peaked at the ends for $m>1$. (b) Populations of the ends, of the even intermediate sites $2,4,6$ and of the odd sites during the transfer in the zig-zag chain with nine qubits and $m=20$. (c) Populations of the ends and of the intermediate sites in the dome chain with nine qubits and $m=20$. The dashed lines represent the large-detuning limits: the effective Krawtchouk chain on the five even sites in (b), and the two-level system~\eqref{eq:Hends} in (c). The largest couplings are $9.1$ in (b) and $157$ in (c), in units of $\Jc$.}
\label{fig:dome}
\end{figure*}

The physical origin of the effective coupling between the ends can be understood by eliminating the intermediate block. Ordering the two ends before the intermediate sites, we write
\[
J=\begin{pmatrix}
0&C\\
C^{\mathsf T}&J_I
\end{pmatrix},
\]
where $C$ contains the couplings connecting the ends to the intermediate block.

For an eigenstate of energy $\lambda$, with components $\psi_E$ and $\psi_I$ on the ends and intermediate sites, respectively, the eigenvalue equation yields
\[
\psi_I=(\lambda\id-J_I)^{-1}C^{\mathsf T}\psi_E.
\]
Substituting into the equation for $\psi_E$ gives the exact reduction
\begin{equation}
\lambda\psi_E
=C(\lambda\id-J_I)^{-1}C^{\mathsf T}\psi_E.
\end{equation}

For the two lowest eigenvalues, $\lambda$ remains bounded as $m$ increases, while $J_I=mD+O(1)$. Since $D$ is positive definite, the resolvent can be expanded as
\[
(\lambda\id-J_I)^{-1}
=-J_I^{-1}-\lambda J_I^{-2}+\cdots.
\]
The leading term gives the effective Hamiltonian
\begin{equation}\label{eq:heffdome}
\begin{aligned}
H_{\rm eff}&=-CJ_I^{-1}C^{\mathsf T}\\
&=-J_1^2\big[(J_I^{-1})_{11}\id
+(J_I^{-1})_{1,N-1}\sigma_x\big],
\end{aligned}
\end{equation}
where we have used mirror symmetry.

The diagonal term represents the energy shift induced by virtual transitions from either end into the intermediate block. The off-diagonal term describes the effective coupling between the ends mediated by this block.

Although the intermediate energy levels grow with $m$, the effective coupling does not vanish: the factor $J_1^2$, which grows linearly with $m$, compensates for the $1/m$ dependence of $J_I^{-1}$. More precisely,
\[
\frac{J_1^2}{m}\to\frac{N(N-1)}4,
\qquad
mJ_I^{-1}\to D^{-1}.
\]
Since $C=O(\sqrt m)$, the difference between the exact reduced eigenvalue equation and its leading-order approximation is $O(m^{-1})$. The limiting effective Hamiltonian must therefore reproduce the two exact low-energy eigenvalues and their reflection parities. Hence
\begin{equation}\label{eq:heff}
\lim_{m\to\infty}H_{\rm eff}
=H_{\rm ends}.
\end{equation}
Comparison with Eqs.~\eqref{eq:Hends} and~\eqref{eq:heffdome} also provides the exact inverse matrix elements
\begin{equation}
(D^{-1})_{11}=\frac2N,\qquad
(D^{-1})_{1,N-1}
=\frac{2(-1)^N}{N(N-1)}.
\end{equation}

Equation~\eqref{eq:Hends} is the SWAP Hamiltonian of Ref.~\cite{Hefei2} (their Eqs.~(68)--(70)), derived there for three, four and five qubits and obtained numerically for longer chains. The exact solution establishes this result for every chain length $N+1\geq3$.

Up to an overall phase, the resulting two-level evolution is
\begin{equation}
\e^{-\ii tH_{\rm ends}}\ket0
\propto
\cos(t/2)\ket0+\ii(-1)^N\sin(t/2)\ket N.
\end{equation}
The end populations consequently approach $\cos^2(t/2)$ and $\sin^2(t/2)$, uniformly in time [Fig.~\ref{fig:dome}(c)]. In particular, the transfer probability at $t=\pi$ approaches unity irrespective of the arithmetic condition on $m$ required for exact PST at finite detuning.

Transfer mediated by two eigenstates localized at the ends is known in other settings, including chains with local energy barriers~\cite{Lorenzo} and chains with weakly coupled end qubits~\cite{Wojcik}. The dome chain provides an exactly solvable realization of this mechanism, with explicit low-energy eigenstates, controlled population suppression and an effective coupling determined by the exact spectral splitting.

\section{Two mechanisms for protecting quantum state transfer}\label{sec:twoways}

The exact solutions of the zig-zag and dome chains reveal two distinct mechanisms by which detuning can reduce the exposure of an excitation to imperfections on selected sites. Their main properties are summarized in Table~\ref{tab:compare}.

\begin{table*}[t]
\caption{\label{tab:compare}Comparison of the zig-zag and dome chains with $N+1$ qubits, with $N=2K$ for the zig-zag chain. The fractions entering the PST conditions are in lowest terms, with $M_1$, $M_2$ and $M$ odd. The asymptotic estimates are for large $m$ at fixed $N$.}
\begin{ruledtabular}
\begin{tabular}{lll}
 & Zig-zag chain & Dome chain\\
\hline
Detuned sites & $K$ odd sites & $N-1$ intermediate sites\\
Local fields & Alternating & Parabolic\\
Orthogonal polynomials & Dual $-1$ Hahn & Dual Hahn\\
Spectrum & Two bands of unit spacing & Quadratic\\
PST condition & $2m+1=M_1/M_2$ & $m=2q/M$\\
Shortest PST time & $M_2\pi$ & $M\pi$\\
Balanced FR at half the PST time
& Forbidden for $N\geq4$ without deformation
& $q$ odd\\
Low-energy subspace & $K+1$ levels & Two levels\\
Effective dynamics & Krawtchouk chain on even sites & Exchange between the ends\\
Uniform error of projected dynamics
& $K/(m+K)$ & $2\max(I_0,I_1)$\\
Population of detuned sites
& $\leq K/m+O(m^{-2})$
& $\leq4(H_{N-1}-1+1/N)/m+O(m^{-2})$\\
Largest coupling for $N=2K$, $K\geq2$
& $\sim\sqrt{mK}$
& $\sim\tfrac12mK\sqrt{K^2-1}$\\
\end{tabular}
\end{ruledtabular}
\end{table*}

For three qubits, the two chains coincide: the dome chain with parameter $m$ is the zig-zag chain with parameter $m/2$. The selection rule $m\equiv2\pmod4$ for balanced revival in the dome chain then coincides with the condition that the zig-zag detuning parameter be an odd integer.

For an odd number of qubits greater than three, however, the two architectures differ: the detuned sites of the zig-zag chain are not coupled to one another, whereas those of the dome chain form a single strongly coupled block.

This distinction is reflected in the spectra. The lower band of the zig-zag chain contains as many levels as there are undetuned sites, whereas the low-energy doublet of the dome chain corresponds to its two undetuned ends. The low-energy Hamiltonians built on these exact levels, $H_{\rm low}$ for the zig-zag chain [Eq.~\eqref{eq:Hlow}] and $H_{\rm ends}$ for the dome chain [Eq.~\eqref{eq:Hends}], approximate the corresponding projected evolutions with an error of order $1/m$, uniformly in time (Secs.~\ref{sec:krawtchouk} and~\ref{sec:dometwo}).

The two architectures thus exhibit very different spatial dynamics. In the zig-zag chain, the excitation propagates along the even sublattice. At $t=\pi/2$, the population of the even intermediate sites tends to $1-2^{1-K}$ as $m\to\infty$. These sites participate fully in the transfer and are not protected by detuning. In the dome chain, by contrast, the total population of all intermediate sites remains of order $1/m$ throughout the evolution, and the end populations approach $\cos^2(t/2)$ and $\sin^2(t/2)$ [Fig.~\ref{fig:dome}(b,c)].

A common feature of the two chains is the reduced importance of the arithmetic conditions on $m$ in the large-detuning limit. Although these conditions remain necessary for exact PST at finite $m$, the transfer probability at $t=\pi$ approaches unity in both chains, irrespective of whether they are satisfied. This follows from the concentration of the spectral weight of the initial excitation in the low-energy subspace. This mechanism differs from pretty good state transfer~\cite{GKSS,VZapst}, in which the Hamiltonian is fixed and the transfer probability comes arbitrarily close to unity at suitable times. Here, the dimensionless time is fixed at $t=\pi$ and the detuning parameter increases within each exactly solvable family.

\subsection{Sensitivity to local frequency errors}

The two architectures differ in which sites are protected against local frequency errors. This can be understood from their effective Hamiltonians.

In both cases, let $C$ denote the matrix coupling the undetuned sites to the detuned ones, and let $D_m$ denote the Hamiltonian of the detuned subspace. The leading-order effective Hamiltonian is of the form
\begin{equation}
H_{\rm eff}=-CD_m^{-1}C^{\mathsf T}.
\end{equation}
For the zig-zag chain, $D_m=2m\id$ and $C=A_{eo}$, while for the dome chain, $D_m=J_I$ and $C$ couples the two ends to the intermediate block.

Consider a perturbation $\delta B$ of the local fields on the detuned sites, leaving the couplings unchanged. Expanding the inverse of $D_m+\delta B$ gives, to first order,
\begin{equation}
\delta H_{\rm eff}
=CD_m^{-1}\,\delta B\,D_m^{-1}C^{\mathsf T}.
\end{equation}
In both architectures, $\|C\|=O(\sqrt m)$ and $\|D_m^{-1}\|=O(m^{-1})$. Consequently,
\begin{equation}
\|\delta H_{\rm eff}\|
=O\left(\frac{\|\delta B\|}{m}\right).
\end{equation}
Thus, in the effective description, frequency errors on the detuned sites are attenuated as the detuning increases. Errors on the undetuned sites, on the other hand, enter the effective Hamiltonian directly.

The dome chain therefore has the advantage of attenuating the effects of frequency errors on all its intermediate sites, whereas the zig-zag chain does so only on the odd sites. This is consistent with the numerical observations of Ref.~\cite{Hefei2}.

\subsection{The cost of population suppression}

The broader protection offered by the dome chain comes at a cost. The couplings of the zig-zag chain grow as $\sqrt m$, with
\begin{equation}
J_{\max}^{\rm zz}\sim\sqrt{mK}.
\end{equation}
For the dome chain, the intermediate couplings grow linearly with $m$. For $N=2K$, with $K\geq2$, the largest coupling behaves as
\begin{equation}
J_{\max}^{\rm dome}
\sim\frac m2K\sqrt{K^2-1},
\end{equation}
in agreement with the large-detuning behavior discussed in Ref.~\cite{Hefei2}.

To compare the two architectures under a common experimental constraint, suppose that the largest available physical coupling is fixed at $g_{\max}$. Rescaling each Hamiltonian accordingly, the physical time corresponding to the dimensionless transfer time $\tau=\pi$ is
\begin{equation}
T_{\rm phys}=\frac{\pi J_{\max}}{g_{\max}}.
\end{equation}
Along the sequences of detuning parameters for which PST occurs at $\tau=\pi$, the physical transfer time therefore grows as $\sqrt m$ for the zig-zag chain and as $m$ for the dome chain.

Expressed in terms of this physical transfer time, the uniform bounds on the population of the detuned sites scale as
\begin{equation}
\begin{aligned}
P_{\rm det}^{\rm zz}(t)&=O(T_{\rm phys}^{-2}),\\
P_I^{\rm dome}(t)&=O(T_{\rm phys}^{-1}).
\end{aligned}
\end{equation}

The two architectures thus offer distinct trade-offs. The zig-zag chain achieves population suppression at a lower cost in coupling strengths and transfer time, but leaves an entire sublattice exposed to imperfections. The dome chain suppresses the population of every intermediate site, at the expense of larger couplings or longer transfer times. A related trade-off, between transfer fidelity and coupling strengths, is quantified in Ref.~\cite{surgery} for chains obtained by spectral surgery on the uniform chain.

These results characterize the coherent dynamics and the leading-order sensitivity to static frequency errors. A comparison of the actual transfer fidelities in the presence of decoherence would also have to account for the longer evolution times, the noise affecting the undetuned sites and the experimental constraints on the available detunings.

\section{Two-dimensional networks}\label{sec:2d}

The one-dimensional results obtained above also account for the generation of entangled states on two-dimensional networks. The $3\times3$ network of Ref.~\cite{Hefei}, the $3\times4$ network simulated in Ref.~\cite{Hefei2} and the $3\times2$ lattice of Ref.~\cite{Romeiro} can all be understood as Cartesian products of chains.

In the one-excitation sector, the Hamiltonian of a Cartesian product of two chains is the Kronecker sum~\cite{Christandl2005}
\begin{equation}\label{eq:kron}
J=J^{(1)}\otimes\id+\id\otimes J^{(2)}.
\end{equation}
Since the two terms commute, the evolution operator factorizes:
\begin{equation}
\e^{-\ii tJ}
=\e^{-\ii tJ^{(1)}}\otimes\e^{-\ii tJ^{(2)}}.
\end{equation}
The transition amplitude between sites $(\ell,k)$ and $(\ell',k')$ is therefore
\begin{equation}\label{eq:product}
f_{(\ell,k)\to(\ell',k')}(t)
=f^{(1)}_{\ell\ell'}(t)\,f^{(2)}_{kk'}(t).
\end{equation}

Suppose that the two chains, with $N_1+1$ and $N_2+1$ sites, exhibit fractional revival between their ends at the same time $\tau$. An excitation initially localized at the corner $(0,0)$ then evolves into a superposition supported on the four corners, with amplitudes
\begin{equation}\label{eq:corners}
\begin{gathered}
\zeta_0^{(1)}\zeta_0^{(2)},\qquad
\zeta_0^{(1)}\zeta_{N_2}^{(2)},\\
\zeta_{N_1}^{(1)}\zeta_0^{(2)},\qquad
\zeta_{N_1}^{(1)}\zeta_{N_2}^{(2)}.
\end{gathered}
\end{equation}
A balanced revival in each direction thus produces a four-qubit W state, up to local phases.

This construction accounts for the W state generated on the four corners of the $3\times3$ network of Ref.~\cite{Hefei}, where balanced fractional revival is achieved by the isospectral deformation discussed in Sec.~\ref{sec:alt}.

For three-qubit chains, however, the deformation is unnecessary. As shown in Sec.~\ref{sec:alt}, the undeformed zig-zag chain with odd integer $m$ exhibits balanced fractional revival at $\tau=\pi/2$. The Cartesian product of two such chains therefore generates a four-qubit W state without breaking mirror symmetry.

This alternative also offers an advantage in transfer time. For $m=1$, the dimensionless time $\tau J_{\max}$ is approximately $1.92$, compared with $2.90$ for the isospectrally deformed Krawtchouk chain ($m=0$, $\theta=\pi/8$), which revives at $\tau=\pi$. At fixed maximal coupling, the W state is thus generated more rapidly, at the expense of introducing a local detuning.

Similarly, the $3\times4$ network of Ref.~\cite{Hefei2} is the Cartesian product of two dome chains with three and four sites. For integer $m\equiv2\pmod4$, both chains exhibit balanced fractional revival at $\tau=\pi/2$, as established in Sec.~\ref{sec:domepst}. Their product therefore generates a W state on the four corners of the network.

The same factorization principle accounts for the W states on all six sites of the $3\times2$ lattice of Ref.~\cite{Romeiro}, where the excitation spreads uniformly over each of the constituent chains.

Cartesian products of chains thus provide a direct extension of one-dimensional fractional revival to higher-dimensional networks. A complementary approach to the generation of W states on distant qubits using junctions of chains is developed in Refs.~\cite{Letter,PRXQ}.

\section{Conclusion}\label{sec:concl}

The zig-zag and dome chains, recently designed to protect quantum state transfer on superconducting processors, suppress the population of their detuned qubits by two distinct mechanisms. Their identification with exactly solvable models introduced in earlier studies of perfect state transfer, the dual $-1$ Hahn chain~\cite{VZdm1H} and the dual Hahn chain~\cite{ACDE}, has allowed us to characterize these mechanisms analytically and to quantify their costs.

In the zig-zag chain, the excitation propagates along an effective Krawtchouk chain formed by the undetuned sites. In the dome chain, the two ends exchange the excitation through a strongly coupled block of intermediate sites, and the dynamics reduces to that of a two-level system. In both cases, we have obtained exact spectral representations of the low-energy Hamiltonians and established the convergence of the projected dynamics uniformly in time. The suppression of the population of the detuned sites has been quantified analytically, as has the reduced sensitivity of the transfer to the arithmetic conditions on the detuning parameter in the large-detuning limit.

Our analysis also reveals a limitation of alternating-field architectures: mirror-symmetric chains with alternating fields and an odd number of sites greater than three cannot exhibit nontrivial fractional revival between their ends. The interpretation of fractional revival in terms of simultaneous perfect returns in the two reflection sectors makes the origin of this obstruction transparent. It also explains why the five-qubit chain of Ref.~\cite{Hefei}, which keeps the alternating fields, had to break the mirror symmetry, while the three-qubit chains did not. The latter observation provides an alternative protocol for generating W states on the corners of two-dimensional networks.

From a mathematical perspective, the zig-zag and para-Krawtchouk chains emerge as two regimes of a single spectral family. While the interlaced lattices of the para-Krawtchouk spectrum allow fractional revival, the separated lattices of the zig-zag spectrum give rise to alternating fields. Neither exact perfect state transfer nor exact nontrivial end-to-end fractional revival is possible in the intermediate regime of partially overlapping lattices. Finding simple explicit expressions for the recurrence coefficients in this regime and identifying a common algebraic framework for the two solvable regimes remain open problems. The connections with the complementary Bannai--Ito and para-Bannai--Ito polynomials~\cite{GVZCBI,PBI}, together with the unified treatment of para families in Ref.~\cite{Para}, suggest natural avenues for further investigation.

From a physical perspective, the two architectures offer different trade-offs between population suppression, coupling strengths and transfer times. Their exact solutions provide a basis for investigating these trade-offs in the presence of noise and fabrication imperfections. A quantitative comparison under common experimental constraints would help determine which detuning strategy is best suited to a given quantum information task.

\begin{acknowledgments}
The research of L.V. is supported in part by a Discovery Grant from the Natural Sciences and Engineering Research Council (NSERC) of Canada. L.M. holds a postdoctoral fellowship supported by this grant.
R.I.N. is supported in part by the National Science Foundation under grants PHY 2310594 and PHY 2609869. C.T. is supported by
the National Science Foundation under grant ExpandQISE
OSI 2427020.
\end{acknowledgments}

\section*{Data availability}
The scripts that check the statements of this paper and draw its figures are available at doi:10.5281/zenodo.24983002.

\section*{AI Use Disclosure.}
Parts of the derivations, drafting and the numerical checks were carried out with the assistance of Claude Opus 5.5 and Claude Fable 5.2 (Anthropic) and of ChatGPT Pro 6.2 (OpenAI). The authors directed the work, checked the derivations and the computations, and take full responsibility for the results. 

\appendix

\section{Dual Hahn structure of the zig-zag chain}\label{app:dualhahn}

This appendix establishes the identification of the sublattice matrices $M_e=A_{eo}A_{oe}$ and $M_o=A_{oe}A_{eo}$ of Sec.~\ref{sec:sublattice} with dual Hahn Jacobi matrices, and the corresponding factorization of the orthogonal polynomials of the zig-zag chain.

\subsection{Identification of the sublattice Jacobi matrices}\label{app:blocks}

The dual Hahn polynomials $R_k(y(x);\gamma,\gamma,N')$ with equal parameters~\cite{KLS}, orthogonal on the grid $y(x)=x(x+2\gamma+1)$, $x=0,\dots,N'$, satisfy the recurrence relation
\begin{equation}\label{eq:dualhahnrec}
y(x)R_k=\mathcal A_kR_{k+1}
-(\mathcal A_k+\mathcal C_k)R_k
+\mathcal C_kR_{k-1},
\end{equation}
where
\begin{equation}\label{eq:AC}
\begin{aligned}
\mathcal A_k&=(k+\gamma+1)(k-N'),\\
\mathcal C_k&=k(k-\gamma-N'-1).
\end{aligned}
\end{equation}
The corresponding Jacobi matrix has diagonal entries $-(\mathcal A_k+\mathcal C_k)$ and squared off-diagonal entries $\mathcal A_k\mathcal C_{k+1}$.

The couplings~\eqref{eq:zz} of the zig-zag chain can be written separately for even and odd indices as
\begin{equation}\label{eq:Jparity}
\begin{aligned}
J_{2k}^2&=k(K-k+m+\tfrac12),\\
J_{2k+1}^2&=(k+m+\tfrac12)(K-k).
\end{aligned}
\end{equation}
With the boundary convention $J_0=J_{N+1}=0$, the diagonal entries and squared off-diagonal entries of $M_e$ are therefore
\begin{equation}\label{eq:evenblock}
\begin{aligned}
J_{2k}^2+J_{2k+1}^2
&=2k(K-k)+K(m+\tfrac12),\\
J_{2k+1}^2J_{2k+2}^2
&=(k+1)(k+m+\tfrac12)\\
&\quad\times(K-k)(K-k+m-\tfrac12).
\end{aligned}
\end{equation}
Comparison with the dual Hahn recurrence coefficients shows that $M_e$ is the Jacobi matrix associated with $R_k(y;m-\tfrac12,m-\tfrac12,K)$. Its eigenvalues are accordingly $y_k=k(k+2m)$, $k=0,\dots,K$.

Similarly, the diagonal entries and squared off-diagonal entries of $M_o$ are $J_{2k+1}^2+J_{2k+2}^2$ and $J_{2k+2}^2J_{2k+3}^2$, respectively. They are those of the dual Hahn Jacobi matrix associated with $R_k(y;m+\tfrac12,m+\tfrac12,K-1)$, up to a uniform diagonal shift of $2m+1$. The eigenvalues of $M_o$ are therefore, for $x=0,\dots,K-1$,
\[
x(x+2m+2)+2m+1=(x+1)(x+2m+1),
\]
that is, the eigenvalues $y_k$ of Eq.~\eqref{eq:yk}, with $k=x+1$. As expected, the two blocks share the eigenvalues $y_k$, $k=1,\dots,K$, while the even block contains the additional eigenvalue $y_0=0$.

\subsection{Quadratic factorization of the dual \texorpdfstring{$-1$}{-1} Hahn polynomials}\label{app:factor}

The decomposition into sublattices is also reflected in the factorization of the monic orthogonal polynomials of the chain. Since the fields vanish on the even sites and are equal to $2m$ on the odd sites, the recurrence relation of the monic polynomials $P_\ell$ (Sec.~\ref{sec:setup}) reads
\begin{align*}
P_{2k+1}(\lambda)&=\lambda P_{2k}(\lambda)
-J_{2k}^2P_{2k-1}(\lambda),\\
P_{2k+2}(\lambda)&=(\lambda-2m)P_{2k+1}(\lambda)
-J_{2k+1}^2P_{2k}(\lambda).
\end{align*}
Starting with $P_0=1$ and $P_1=\lambda$, one obtains by induction
\begin{equation}\label{eq:factor}
\begin{aligned}
P_{2k}(\lambda)&=p_k(y),\\
P_{2k+1}(\lambda)&=\lambda q_k(y),
\end{aligned}
\end{equation}
where $y=\lambda(\lambda-2m)$ and $p_k$ and $q_k$ are monic polynomials of degree $k$. Substitution into the recurrence relations yields
\begin{equation}\label{eq:coupled}
\begin{aligned}
q_k(y)&=p_k(y)-J_{2k}^2q_{k-1}(y),\\
p_{k+1}(y)&=yq_k(y)-J_{2k+1}^2p_k(y).
\end{aligned}
\end{equation}
Eliminating $q_k$ gives
\begin{align*}
p_{k+1}(y)={}&
(y-J_{2k}^2-J_{2k+1}^2)p_k(y)\\
&-J_{2k-1}^2J_{2k}^2p_{k-1}(y),
\end{align*}
which is precisely the monic recurrence relation associated with $M_e$. Similarly, eliminating $p_k$ gives the recurrence relation associated with $M_o$. The $p_k$ and $q_k$ are thus the monic polynomials of $M_e$ and $M_o$, given by the dual Hahn polynomials of Appendix~\ref{app:blocks}, and Eqs.~\eqref{eq:factor} express the orthogonal polynomials of the zig-zag chain, that is, the dual $-1$ Hahn polynomials~\eqref{eq:chi}, in terms of these two families.

\subsection{Christoffel transformation}\label{app:christoffel}

Setting $y=0$ in the second relation~\eqref{eq:coupled} gives $p_{k+1}(0)=-J_{2k+1}^2p_k(0)$, so that $p_k(0)\neq0$ for $k\le K$. The same relation then implies
\begin{equation}\label{eq:christoffel}
q_k(y)=\frac{1}{y}
\left(p_{k+1}(y)-\frac{p_{k+1}(0)}{p_k(0)}p_k(y)\right).
\end{equation}
The $q_k$ are therefore obtained from the $p_k$ by a Christoffel transformation at $y=0$. At the level of the orthogonality measure, this transformation amounts to multiplying the weights by $y$ and renormalizing, thereby removing the spectral point $y=0$. Here the $p_k$ are orthogonal with respect to the spectral measure of $M_e$ at the site~$0$, with the weights $\rho_k$ of Eq.~\eqref{eq:rho} at the points $y_k$, $k=0,\dots,K$. The $q_k$ are then orthogonal with respect to the weights $y_k\rho_k/J_1^2$, $k=1,\dots,K$, normalized by the first moment~\eqref{eq:moment}. These are the weights of the spectral measure of $M_o$ at the site~$1$: the first row of $M_eu_k=y_ku_k$ gives $\langle1|v_k\rangle=\sqrt{y_k}\,\langle0|u_k\rangle/J_1$.

The quadratic factorization of the dual $-1$ Hahn polynomials in terms of two families of dual Hahn polynomials and the Christoffel relation between them were established for general parameters $\alpha$ and $\beta$ in Ref.~\cite{TVZ}. In the present setting, these properties acquire a physical interpretation in terms of the decomposition into even and odd sublattices.

\section{Spectral weights and large-detuning asymptotics}\label{app:weights}

By Eq.~\eqref{eq:w}, the spectral weights of a mirror-symmetric chain are $w_s=\sqrt{h_N}/|P'_{N+1}(\lambda_s)|$, where $h_N=J_1^2\cdots J_N^2$ and $P'_{N+1}(\lambda_s)=\prod_{t\neq s}(\lambda_s-\lambda_t)$. For the two chains of this paper, both factors have closed forms, which give the weights together with their normalization. We also derive the large-detuning behavior of the dome chain used in Sec.~\ref{sec:dometwo}.

\subsection{Weights of the zig-zag chain}\label{app:wzz}

For the spectrum~\eqref{eq:spec}, the product $P'_{N+1}(\lambda)$ splits into the contributions of the two bands. For the lower band,
\begin{equation}\label{eq:Pplow}
|P'_{N+1}(-K+s)|=s!\,(K-s)!\,(2m+K-s+1)_K,
\end{equation}
with $s=0,\dots,K$, and for the upper band,
\begin{equation}\label{eq:Ppup}
|P'_{N+1}(2m+K-s)|=s!\,(K-1-s)!\,(2m+K-s)_{K+1},
\end{equation}
with $s=0,\dots,K-1$. In each case, the factorials come from the other levels of the same band, and the Pochhammer symbol from the levels of the other band.

The product of the couplings follows from Eq.~\eqref{eq:zz}. Since $\ell$ and $N+1-\ell$ run over the same values,
\begin{equation}\label{eq:hNzz}
\sqrt{h_N}=\frac1{2^N}\prod_{\ell=1}^N[\ell]_m=K!\,(m+\tfrac12)_K,
\end{equation}
the even indices $\ell=2j$ contributing the factors $2j$ and the odd indices $\ell=2j-1$ the factors $2j-1+2m$, $j=1,\dots,K$. For $s=0$, Eq.~\eqref{eq:w} then gives
\begin{equation}\label{eq:wmK}
w(-K)=\frac{(m+\frac12)_K}{(K+2m+1)_K},
\end{equation}
which is $1/\mathcal N$ with the second expression in Eq.~\eqref{eq:norm}. The ratios of the other weights to $w(-K)$ follow from Eqs.~\eqref{eq:Pplow} and~\eqref{eq:Ppup}. With the identities
\begin{equation}\label{eq:pochratio}
\begin{aligned}
\frac{(K+2m+1)_K}{(K+2m-s+1)_K}&=\frac{\ff{(2K+2m)}s}{\ff{(K+2m)}s},\\
\frac{(K+2m+1)_K}{(K+2m-s)_{K+1}}&=\frac{\ff{(2K+2m)}s}{\ff{(K+2m)}{s+1}},
\end{aligned}
\end{equation}
obtained by cancelling the common factors, they give Eqs.~\eqref{eq:wzz}. Finally, the duplication formula $(2a)_{2K}=4^K(a)_K(a+\tfrac12)_K$, applied with $a=m+\tfrac12$ to $(2m+1)_{2K}=(2m+1)_K(K+2m+1)_K$, gives the first expression in Eq.~\eqref{eq:norm}.

\subsection{Weights and profile of the dome chain}\label{app:wdome}

The same method gives the weights~\eqref{eq:wdome} of the dome chain. With $\varepsilon=1/m$, the eigenvalues~\eqref{eq:domespec} read $\lambda_k=\tfrac m2k(k-1+2\varepsilon)-\tfrac N2$, so that
\begin{equation}\label{eq:domediff}
\lambda_k-\lambda_j=\tfrac m2(k-j)(k+j-1+2\varepsilon).
\end{equation}
Hence $|P'_{N+1}(\lambda_0)|=(m/2)^NN!\,(2\varepsilon)_N$ and, for $k=1,\dots,N$,
\begin{equation}\label{eq:Ppdome}
|P'_{N+1}(\lambda_k)|=\Big(\frac m2\Big)^N\frac{k!\,(N-k)!\,(k-1+2\varepsilon)_{N+1}}{2k-1+2\varepsilon}.
\end{equation}
The couplings~\eqref{eq:domechain} give
\begin{equation}\label{eq:hNdome}
\sqrt{h_N}=\frac{N!\,m^N(\varepsilon)_N}{2^N},
\end{equation}
since $\prod_{\ell=1}^N[(\ell-1)m+1]=\prod_{\ell=1}^N[(N-\ell)m+1]=m^N(\varepsilon)_N$. Equation~\eqref{eq:w} then yields $w_0=(\varepsilon)_N/(2\varepsilon)_N$ and Eq.~\eqref{eq:wdome}.

The profile~\eqref{eq:pi} is the beta-binomial distribution with the parameters $(\varepsilon,\varepsilon)$, whose mean is $N/2$ and whose variance is $N(N+2\varepsilon)/[4(1+2\varepsilon)]$. Hence
\begin{equation}\label{eq:Q1norm}
\|Q_1\|^2=\sum_{\ell=0}^N\pi_\ell\Big(1-\frac{2\ell}N\Big)^2=\frac{N+2\varepsilon}{N(1+2\varepsilon)}.
\end{equation}
The shape of the profile is governed by the ratio
\begin{equation}\label{eq:ratio}
\frac{\pi_{\ell+1}}{\pi_\ell}-1=\frac{(\varepsilon-1)(N-2\ell-1)}{(\ell+1)(\varepsilon+N-\ell-1)}.
\end{equation}
For $\ell<(N-1)/2$, its sign is that of $\varepsilon-1$, and the profile is symmetric, $\pi_{N-\ell}=\pi_\ell$. It therefore increases from the ends to the center for $m<1$, is flat for $m=1$, and decreases from the ends to the center for $m>1$.

\subsection{Dome chain at large detuning}\label{app:asym}

When $m\to\infty$, that is, $\varepsilon\to0$,
\begin{equation}\label{eq:pochexp}
(\varepsilon)_r=\varepsilon\,(r-1)!\,\big[1+\varepsilon H_{r-1}+O(\varepsilon^2)\big],\qquad r\ge1,
\end{equation}
with $H_0=0$. For $0<\ell<N$, Eq.~\eqref{eq:pi} then gives
\begin{equation}\label{eq:piexp}
\pi_\ell=\frac{\varepsilon N}{2\ell(N-\ell)}\big[1+O(\varepsilon)\big],
\end{equation}
which is Eq.~\eqref{eq:pilarge}. Since $N/[\ell(N-\ell)]=1/\ell+1/(N-\ell)$, the sum of these terms over the intermediate sites is $\varepsilon H_{N-1}$. As $I_0=1-2\pi_0=\sum_{0<\ell<N}\pi_\ell$, this gives the first relation~\eqref{eq:I01}. Similarly,
\begin{equation}\label{eq:I1sum}
I_1=\frac1{\|Q_1\|^2}\sum_{0<\ell<N}\Big(1-\frac{2\ell}N\Big)^2\pi_\ell,
\end{equation}
where $\|Q_1\|^2=1+O(\varepsilon)$ by Eq.~\eqref{eq:Q1norm}, and the identity $(N-2\ell)^2=N^2-4\ell(N-\ell)$ gives the second relation~\eqref{eq:I01}. Finally, since $w_0=\pi_0$ and $w_1=\pi_0/\|Q_1\|^2$, the weight of the other eigenvectors in $\ket0$ is exactly
\begin{equation}\label{eq:restexact}
1-w_0-w_1=\tfrac12(I_0+I_1),
\end{equation}
which gives Eq.~\eqref{eq:rest}.

\end{document}